\documentclass[pdflatex,sn-mathphys-num]{sn-jnl}

\usepackage{amsmath,amssymb,amsfonts}
\usepackage{amsthm}
\usepackage{mathtools}
\usepackage{enumitem}

\newcommand{\C}{\mathcal{C}}
\newcommand{\D}{\mathcal{D}}
\newcommand{\E}{\mathcal{E}}
\newcommand{\supp}{\operatorname{supp}}
\newcommand{\wt}{\operatorname{wt}}
\newcommand{\Tr}{\operatorname{Tr}}

\theoremstyle{thmstyleone}
\newtheorem{theorem}{Theorem}[section]
\newtheorem{proposition}[theorem]{Proposition}
\newtheorem{lemma}[theorem]{Lemma}
\newtheorem{corollary}[theorem]{Corollary}
\theoremstyle{thmstylethree}
\newtheorem{definition}[theorem]{Definition}
\theoremstyle{thmstyletwo}
\newtheorem{example}[theorem]{Example}
\newtheorem{remark}[theorem]{Remark}

\begin{document}

\title[Dually almost MDS and near MDS additive codes]{Dually almost MDS and near MDS additive codes}

\author*[1]{\fnm{Javier} \sur{de la Cruz}}\email{jdelacruz@uninorte.edu.co}
\author[2]{\fnm{Edgar} \sur{Mart\'inez-Moro}}\email{edgar.martinez@uva.es}
\author[3]{\fnm{Ricardo Luis} \sur{Villanueva-Polanco}}\email{rpolanco@uninorte.edu.co}
\author[4]{\fnm{Alfred} \sur{Wassermann}}\email{alfred.wassermann@uni-bayreuth.de}

\affil*[1]{\orgdiv{Departamento de Matem\'aticas y Estad\'istica}, \orgname{Universidad del Norte}, \orgaddress{\city{Barranquilla}, \country{Colombia}}}
\affil[2]{\orgdiv{Institute of Mathematics (IMUVa)}, \orgname{Universidad de Valladolid}, \orgaddress{\city{Valladolid}, \country{Spain}}}
\affil[3]{\orgdiv{Systems and Computing Engineering}, \orgname{Universidad del Norte}, \orgaddress{\city{Barranquilla}, \country{Colombia}}}
\affil[4]{\orgdiv{Lehrstuhl f\"ur Mathematik und ihre Didaktik, Mathematisches Institut}, \orgname{Universit\"at Bayreuth}, \orgaddress{\city{Bayreuth}, \country{Germany}}}

\abstract{We study two extensions of almost MDS codes to additive codes
over finite fields, namely dually almost MDS codes, for which both the
code and its dual have Singleton defect one, and near-MDS codes, defined
through generalized Singleton defects. We characterize both classes in
terms of generalized Hamming weights and anticode profiles. For an
$\mathbb F_q$-linear code over $\mathbb F_{q^m}$ of $\mathbb F_q$-dimension
$k>m$, we prove that the two notions coincide when $m\mid k$, whereas
neither implies the other in general when $m\nmid k$. For dually almost
MDS codes with fixed parameters and minimum distance $d$, the weight
distribution is determined by the number of codewords of weight $d$
in integral dimension and by the numbers of codewords of weights $d$
and $d+1$ in fractional dimension. We also study the minimum-weight
supports and their relation to Steiner systems, construct dually almost
MDS subcodes of generalized Reed--Solomon codes and discuss applications
to quantum stabilizer codes.}

\keywords{Additive code, dually AMDS code, near-MDS code, generalized Hamming weight, Steiner system}

\pacs[MSC Classification]{94B05, 94B15, 05B05}

\maketitle

\section{Introduction}

Let $\mathbb F=\mathbb F_q$ and $\mathbb K=\mathbb F_{q^m}$. An $\mathbb F$-additive code of length $n$ over $\mathbb K$ is an $\mathbb F$-subspace of $\mathbb K^n$, not necessarily $\mathbb K$-linear. If such a code has $\mathbb F$-dimension $k$ and minimum distance $d$, it satisfies the Singleton bound $d\leq n-\lceil k/m\rceil+1$, and we call it almost MDS (AMDS) if $d$ is one less than this bound, and dually AMDS if both the code and its dual are AMDS. In this paper, we study dually AMDS additive codes and an additive version of near-MDS codes, defined through generalized Hamming weights, and we ask which properties of their linear counterparts survive when $m>1$.

Codes close to the Singleton bound have been studied for a long time. Codes of Singleton defect one were introduced in \cite{deBoer96}, and near-MDS codes, for which the dual code also has defect one, in \cite{DodunekovLandjev}. For these codes, the weight distribution is determined by the number of minimum-weight codewords, and, when there are no codewords of weight $d+1$, the minimum-weight supports form an upper Steiner system \cite{FaldumWillems}; near-MDS codes holding designs were constructed in \cite{DingTang}. The length of such codes is governed by arcs and maximal arcs in finite geometry; see \cite{LandjevRousseva} for a survey of near-MDS codes and \cite{AldersonLength,AldersonBall} for recent length bounds for arbitrary and for additive codes. In the rank metric, dually almost MRD codes were studied in \cite{delaCruzAMRD}, where they lead to $q$-Steiner systems \cite{ArRosWil}. Generalized Hamming weights were introduced in \cite{Wei}, and their description through optimal anticodes \cite{Ravagnani} gave a common framework for several metrics, later extended to the sum-rank metric \cite{CGLLMS} and to a distance-free setting \cite{DGR}.

Additive codes gained renewed attention through their
applications to quantum error correction \cite{Calderbank,KKKS06}.
The duality theory of $\mathbb F_q$-linear codes over $\mathbb F_{q^m}$
was studied by Huffman \cite{Huffman}. Short additive quaternary codes were studied in \cite{BlokhuisBrouwer,BEFMP09}, and their optimal parameters in low dimension were determined in \cite{BMP21,Kurz35}. Additive MDS codes were classified over small fields in \cite{BallGamboaLavrauw}, Griesmer-type bounds for integral and fractional dimension were proved in \cite{BallLavrauwPopatia}, and families of additive MDS and almost MDS codes were obtained from generalized and twisted Reed--Solomon codes in \cite{YadavSharma}. The description of additive codes by projective systems of subspaces \cite{BallLavrauwPopatia} has led to optimal parameters in several cases \cite{KurzGriesmer,KrotovKurzOvals} and to a geometric study of the generalized Hamming weights of additive codes \cite{DhaeseleerKurz}. The same metric appears as the folded Hamming metric in \cite{Martinez-U}, and additive group codes with trace duality are studied in \cite{BajalanDelaCruzFotueTabueMartinezMoro,delaCruzProjector}.

In Section~\ref{sec:weights} we describe the generalized Hamming weights of additive codes in several equivalent ways, relate them to the anticode framework of \cite{Ravagnani,CGLLMS}, and define generalized Singleton defects adapted to additive codes, which are monotone only along residue classes modulo $m$. Section~\ref{sec:dually-amds} is devoted to dually AMDS codes. We characterize them by their primal and dual minimum distances, determine their weight distributions and show how they arise as subcodes of $\mathbb K$-linear MDS codes. In Section~\ref{sec:nmds} we define near-MDS additive codes through the generalized Singleton defects and compare them with dually AMDS codes; the two notions coincide in integral dimension and are independent in fractional dimension. Section~\ref{sec:supports} studies the supports of the minimum-weight codewords, which for additive codes carry a type, and relates them to the supports of the dual code and with Steiner systems. It ends with extremal examples of fractional dimension. Section~\ref{sec:quantum} discusses consequences for quantum stabilizer codes and collects some open problems.

\section{Generalized weights and Singleton defects}
\label{sec:weights}

Throughout the paper, let $\mathbb F=\mathbb F_q$, let $\mathbb K=\mathbb F_{q^m}$, put $Q=|\mathbb K|=q^m$, and let $[n]=\{1,\ldots,n\}$. Unless otherwise stated, all vector-space dimensions are taken over $\mathbb F$.

\begin{definition}
An \emph{$\mathbb F$-additive code} of length $n$ over $\mathbb K$ is an $\mathbb F$-subspace $\C\leq \mathbb K^n$. For $x=(x_1,\ldots,x_n)\in \mathbb K^n$, define $\supp(x)=\{i\in[n]:x_i\neq0\}$ and $\wt(x)=|\supp(x)|$. For any subset $A\subseteq\mathbb K^n$, put $\supp(A)=\bigcup_{x\in A}\supp(x)$ and $\wt(A)=|\supp(A)|$, with $\supp(\varnothing)=\varnothing$.
\end{definition}

Write $k=\dim_{\mathbb F}\C$. Then $|\C|=q^k=Q^{k/m}$, and if $\C$ is $\mathbb K$-linear, $k/m=\dim_{\mathbb K}\C$.

The \emph{Hamming distance} between $x,y\in \mathbb K^n$ is $d(x,y)=\wt(x-y)$. Since $\C$ is additive, the minimum distance of a nonzero code is $d(\C)=\min\{\wt(x):x\in\C,\ x\neq0\}$.

For $S\subseteq[n]$, let $\mathbb K^S=\{x\in \mathbb K^n:x_i=0\text{ for all }i\notin S\}$ and let $\pi_S:\mathbb K^n\to \mathbb K^S$ be the coordinate projection. Then $\dim_{\mathbb F} \mathbb K^S=m|S|$. The \emph{puncturing} of $\C$ to $S$ is $\pi_S(\C)$, and the \emph{shortening} of $\C$ to $S$ is $\C(S)=\C\cap \mathbb K^S$. Since $\mathbb K^S$ consists of the vectors whose support is contained in $S$, we have $\C(S)=\{c\in\C:\supp(c)\subseteq S\}=\ker(\pi_{[n]\setminus S}|_\C)$, so that $\dim_{\mathbb F}\C(S)=k-\dim_{\mathbb F}\pi_{[n]\setminus S}(\C)$.

\begin{definition}
\label{def:ghw}
Let $\C\leq \mathbb K^n$ be a nonzero $\mathbb F$-additive code of $\mathbb F$-dimension $k$. For $1\leq r\leq k$, the $r$th \emph{generalized Hamming weight} of $\C$ is $$d_r(\C)=\min\{\wt(\D):\D\leq_{\mathbb F}\C,\ \dim_{\mathbb F}\D=r\}.$$
\end{definition}

Since a set $A\subseteq\mathbb K^n$ and its $\mathbb F$-span have the same support, $d_r(\C)$ is also the minimum of $\wt(A)$ over the subsets $A\subseteq\C$ whose span has dimension $r$, and $d_1(\C)=d(\C)$.

The weights can also be read from a generator matrix, as in the geometric description of \cite{DhaeseleerKurz}.

\begin{proposition}
\label{prop:projective-support-equivalence}
Let $\C\leq \mathbb K^n$ be a nonzero $\mathbb F$-additive code of $\mathbb F$-dimension $k$, and let $G\in \mathbb K^{k\times n}$ be a generator matrix whose rows form an $\mathbb F$-basis of $\C$. Fix an $\mathbb F$-basis of $\mathbb K$, and let $\widehat{G}=(G_1\mid\cdots\mid G_n)\in \mathbb F^{k\times mn}$ be the $\mathbb F$-expanded generator matrix, with $G_i\in \mathbb F^{k\times m}$ the block of the $i$th coordinate. Let $U_i\leq \mathbb F^k$ be the column space of $G_i$. For $1\leq r\leq k$ put
\[d_r^{\mathrm{proj}}(\C)=n-\max\{|\{i\in[n]:U_i\leq H\}|:H\leq \mathbb F^k,\ \operatorname{codim}_{\mathbb F}(H)=r\}.\]
Then $d_r^{\mathrm{proj}}(\C)=d_r(\C)$. In particular, $d_r^{\mathrm{proj}}(\C)$ does not depend on the choice of $G$ or of the $\mathbb F$-basis of $\mathbb K$.
\end{proposition}

\begin{proof}
The map $u\mapsto uG$ is an $\mathbb F$-isomorphism $\mathbb F^k\to\C$, so the $r$-dimensional subcodes are the sets $\D_V=\{uG:u\in V\}$ with $\dim_{\mathbb F} V=r$. All words of $\D_V$ vanish at $i$ if and only if $uG_i=0$ for every $u\in V$, that is, if and only if $U_i\leq V^\perp$, where $\perp$ denotes the orthogonal complement with respect to the standard dot product on $\mathbb F^k$, which is unrelated to the duality $\perp_\sigma$ introduced below. Hence $\wt(\D_V)=n-|\{i:U_i\leq V^\perp\}|$, and $V\mapsto V^\perp$ is a bijection onto the subspaces of codimension $r$.
\end{proof}

The following description through shortened codes is the one we use most often.

\begin{proposition}
\label{prop:support}
Let $\C\leq \mathbb K^n$ be a nonzero $\mathbb F$-additive code of $\mathbb F$-dimension $k$. For $1\leq r\leq k$,
\begin{align*}
d_r(\C)&=\min\{|S|:S\subseteq[n],\ \dim_{\mathbb F}\C(S)\geq r\}\\
&= n-\max\{|T|:T\subseteq[n],\ \dim_{\mathbb F}\ker(\pi_T|_{\C})\geq r\}.
\end{align*}
\end{proposition}

\begin{proof}
An $r$-dimensional $\D\leq_{\mathbb F}\C$ lies in $\C(\supp(\D))$, and every $r$-dimensional subspace of $\C(S)$ has support contained in $S$. This gives the first equality; the second follows from $\ker(\pi_T|_\C)=\C([n]\setminus T)$.
\end{proof}

For $\mathbb K$-linear codes, we recover the classical generalized weights \cite{Wei}, each repeated $m$ times.

\begin{proposition}
\label{prop:linear}
Suppose that $\C\leq \mathbb K^n$ is $\mathbb K$-linear of $\mathbb K$-dimension $t$, with classical generalized Hamming weights $\delta_1<\cdots<\delta_t$. Then $\dim_{\mathbb F}\C=mt$ and $d_r(\C)=\delta_{\lceil r/m\rceil}(\C)$ for $1\leq r\leq mt$. Thus
\[(d_1,\ldots,d_{mt})=(\underbrace{\delta_1,\ldots,\delta_1}_{m},\ldots,\underbrace{\delta_t,\ldots,\delta_t}_{m}).\]
\end{proposition}

\begin{proof}
For $\D\leq_{\mathbb F}\C$ of dimension $r$, its $\mathbb K$-span $\E$ has the same support and $\dim_{\mathbb K}\E\geq\lceil r/m\rceil$, so $\wt(\D)\geq\delta_{\lceil r/m\rceil}$. Conversely, let $\E\leq_{\mathbb K}\C$ have $\mathbb K$-dimension $s=\lceil r/m\rceil$ and $\wt(\E)=\delta_s$. Since $s\leq r\leq ms$, there is an $r$-dimensional $\mathbb F$-subspace of $\E$ containing a $\mathbb K$-basis of $\E$, and its support is $\supp(\E)$.
\end{proof}

We now turn to duality. Let $\sigma$ be the identity automorphism of $\mathbb K$ or an involution
fixing $\mathbb F$ pointwise, and define $\langle x,y\rangle_\sigma = \Tr_{\mathbb K/\mathbb F}(\sum_{i=1}^n x_i\sigma(y_i))$. For $\sigma=\operatorname{id}$, this is the trace-Euclidean form, and if
$m$ is even and $\sigma(a)=a^{q^{m/2}}$, it is the trace-Hermitian
form. Both are non-degenerate symmetric $\mathbb F$-bilinear forms on $\mathbb K^n$,
and also on each $\mathbb K^S$.

For an additive code $\C$ of dimension $k$, put $\C^{\perp_\sigma} = \{y\in \mathbb K^n:\langle x,y\rangle_\sigma=0\ \forall x\in\C\}$. Non-degeneracy gives $\dim_{\mathbb F}\C^{\perp_\sigma}=mn-k$, and symmetry then gives $(\C^{\perp_\sigma})^{\perp_\sigma}=\C$.

For $S\subseteq[n]$ and an additive code $\mathcal V\le \mathbb K^S$, we write $\mathcal V^{\perp_\sigma,S} = \{z\in \mathbb K^S:\langle x,z\rangle_\sigma=0\ \ \forall x\in\mathcal V\}$ for the dual of $\mathcal V$ taken \emph{inside} $\mathbb K^S$. The form
restricted to $\mathbb K^S$ is symmetric and non-degenerate, so $\dim_{\mathbb F}\mathcal V^{\perp_\sigma,S} = m|S|-\dim_{\mathbb F}\mathcal V$. Here $\mathcal V^{\perp_\sigma,S}=\mathcal V^{\perp_\sigma}\cap \mathbb K^S$,
where $\mathcal V^{\perp_\sigma}$ is the dual in $\mathbb K^n$; the two duals
differ when $S\neq[n]$, because the latter is unconstrained outside $S$.

\begin{remark}
\label{rem:general-forms}
The duality statements about shortenings, weights and supports also hold for a form
$B(x,y)=\sum_{i=1}^n\beta_i(x_i,y_i)$, where each $\beta_i$ is a non-degenerate $\mathbb F$-bilinear form on $\mathbb K$. Write $\C^{\perp_B}=\{y:B(x,y)=0\text{ for all }x\in\C\}$ for the right orthogonal. The coordinate spaces satisfy $(\mathbb K^S)^{\perp_B}=\mathbb K^{[n]\setminus S}$, and Proposition~\ref{prop:puncture} holds with $\perp_B$ in place of $\perp_\sigma$. Applying its dimension formula twice gives $\dim_{\mathbb F}((\C^{\perp_B})^{\perp_B})(S)=\dim_{\mathbb F}\C(S)$ for every $S\subseteq[n]$, even when the double right orthogonal differs from $\C$. By Proposition~\ref{prop:support}, the two codes have the same generalized weights, and they also have the same number of words on each exact support $T$, since for $\C$ this number is $\sum_{U\subseteq T}(-1)^{|T\setminus U|}q^{\dim_{\mathbb F}\C(U)}$. In Section~\ref{sec:quantum}, we use an alternating form to represent commutation in a stabilizer code; for $m=2$, the standard symplectic form $\sum_i(a_ib'_i-b_ia'_i)$ on $(\mathbb F^2)^n$ is of the coordinatewise form above \cite{KKKS06}.
\end{remark}

Duality exchanges puncturing and shortening.

\begin{proposition}
\label{prop:puncture}
For every $S\subseteq[n]$, $(\pi_S(\C))^{\perp_\sigma,S} = \C^{\perp_\sigma}\cap \mathbb K^S = \C^{\perp_\sigma}(S)$. Consequently, $\dim_{\mathbb F}\pi_S(\C)=m|S|-\dim_{\mathbb F}\C^{\perp_\sigma}(S)$ and $\dim_{\mathbb F}\C^{\perp_\sigma}(S)=m|S|-k+\dim_{\mathbb F}\C([n]\setminus S)$.
\end{proposition}

\begin{proof}
For $z\in \mathbb K^S$ and $c\in\C$ we have $\langle\pi_S(c),z\rangle_\sigma=\langle c,z\rangle_\sigma$, because $z$ vanishes outside $S$. The first dimension formula follows from the non-degeneracy of the form on $\mathbb K^S$, and the second from $\dim_{\mathbb F}\pi_S(\C)=k-\dim_{\mathbb F}\C([n]\setminus S)$, since the kernel of $\pi_S$ on $\C$ is $\C([n]\setminus S)$.
\end{proof}

In particular, if $|T|<d_1(\C^{\perp_\sigma})$, then $\C^{\perp_\sigma}(T)=\{0\}$, and therefore
\begin{equation}\label{eq:small-T}
\pi_T(\C)=\mathbb K^T\quad\text{and}\quad\dim_{\mathbb F}\C([n]\setminus T)=k-m|T| .
\end{equation}

Since $(\mathbb K^S)^{\perp_\sigma}=\mathbb K^{[n]\setminus S}$, the last formula of Proposition~\ref{prop:puncture} reads $\dim_{\mathbb F}(\C^{\perp_\sigma}\cap U)=\dim_{\mathbb F}U-\dim_{\mathbb F}\C+\dim_{\mathbb F}(\C\cap U^{\perp_\sigma})$ for $U=\mathbb K^S$. This Delsarte-like identity is the Hamming-metric counterpart of the lemma behind the MacWilliams identities for rank-metric codes \cite{Delsarte78,RavagnaniDuality}, with the coordinate spaces $\mathbb K^S$ in place of the spaces of matrices whose column spaces lie in a prescribed subspace, and the duality results below follow from it.

The generalized weights of $\C$ can be read off from how much of the
code fits inside sets of $s$ coordinates. This is measured by the
following function.

\begin{definition}
For $0\leq s\leq n$, define the \emph{anticode profile} $\alpha_s(\C)=\max\{\dim_{\mathbb F}\C(S):S\subseteq[n],\ |S|=s\}$.
\end{definition}

\begin{proposition}
\label{prop:weights-from-anticode-profile}
Let $\C\leq \mathbb K^n$ be an additive code of dimension $k$. Then
$\alpha_0(\C)=0$, $\alpha_n(\C)=k$, $\alpha_0\leq\alpha_1\leq\cdots\leq\alpha_n$ and $\alpha_{s+1}(\C)-\alpha_s(\C)\leq m$ for $0\leq s<n$. Moreover, for $1\leq r\leq k$, $d_r(\C) = \min\{s\in\{0,\ldots,n\}:\alpha_s(\C)\geq r\}$. Equivalently, $\alpha_s(\C)\geq r$ if and only if $d_r(\C)\leq s$;
hence $\alpha_s(\C) = |\{r:1\leq r\leq k,\ d_r(\C)\leq s\}|$.
\end{proposition}

\begin{proof}
The values $\alpha_0=0$ and $\alpha_n=k$ are clear. If $S\subseteq S'$, then $\C(S)\subseteq\C(S')$, which gives monotonicity. For $i\in S'$, the $i$th coordinate map on $\C(S')$ has kernel $\C(S'\setminus\{i\})$ and image of dimension at most $m$, which gives $\alpha_{s+1}\leq\alpha_s+m$. By Proposition~\ref{prop:support}, $d_r(\C)\leq s$ if and only if $\dim_{\mathbb F}\C(S')\geq r$ for some $S'$ with $|S'|\leq s$, and enlarging $S'$ to size $s$ shows that $\alpha_s(\C)\geq r$ if and only if $d_r(\C)\leq s$. The two formulas follow, since $\alpha_n=k\geq r$ and $\alpha_s\leq k$.
\end{proof}

The anticode profile of $\C$ determines that of its dual.

\begin{proposition}
\label{prop:anticode-profile-duality}
For $0\leq s\leq n$, $\alpha_s(\C) = k-m(n-s)+\alpha_{n-s}(\C^{\perp_\sigma})$.
\end{proposition}

\begin{proof}
Proposition~\ref{prop:puncture}, applied to $[n]\setminus S$, gives $\dim_{\mathbb F}\C(S)=k-m(n-|S|)+\dim_{\mathbb F}\C^{\perp_\sigma}([n]\setminus S)$ for every $S\subseteq[n]$; take maxima over $|S|=s$.
\end{proof}

By Propositions~\ref{prop:weights-from-anticode-profile} and~\ref{prop:anticode-profile-duality}, the multiplicity of $j$ in the multiset $\{d_r(\C)\}$ and that of $n+1-j$ in $\{d_s(\C^{\perp_\sigma})\}$ add up to $m$ for every $1\leq j\leq n$, so the generalized weights of $\C$ determine those of its dual. This is the Wei-type duality of \cite[Theorem~5.9]{CGLLMS} for sum-rank codes with blocks of size $m\times1$; by Remark~\ref{rem:general-forms}, the weights of the dual do not depend on the chosen form. Moreover, for $m>1$, the optimal anticodes in this setting are the coordinate spaces $\mathbb K^S$ \cite[Theorem~3.11]{CGLLMS}, and Proposition~\ref{prop:support} says that $d_r(\C)$ is the least $|S|$ such that $\C\cap\mathbb K^S$ has dimension at least $r$, which is the anticode description of generalized weights of \cite{Ravagnani,CGLLMS}. Generalized weights defined through the maximum weight of a subcode, as in \cite{OggierSboui} for the rank metric, do not have this property \cite[Remark~40]{Ravagnani}. The same happens for additive codes: in $\mathbb F_4^3$, the $\mathbb F_2$-additive codes $\{(0,a,a):a\in\mathbb F_4\}$ and $\{(0,0,0),(0,1,1),(1,0,1),(1,1,0)\}$ both have maximum-weight hierarchy $(2,2)$, while for their trace-Euclidean duals these hierarchies are $(1,1,3,3)$ and $(1,2,3,3)$.

We now turn to Singleton-type bounds. Let $\C\leq \mathbb K^n$ be a nonzero $\mathbb K$-linear code of $\mathbb K$-dimension $t$. Its classical generalized weights satisfy $\delta_s(\C)\leq n-t+s$ \cite{Wei}, and the classical defect is $\Delta_s^{\mathrm{cl}}(\C)=n-t+s-\delta_s(\C)$.

For an $\mathbb F$-additive code of dimension $k$ and minimum distance $d$, deleting any $d-1$ coordinates is injective on $\C$, so $k\leq m(n-d+1)$, i.e., $d\leq n-\lceil k/m\rceil+1$.

\begin{definition}
\label{def:mds-qmds-amds}
Let $\C\leq \mathbb K^n$ be a nonzero $\mathbb F$-additive code of dimension $k$ and minimum distance $d$.
\begin{enumerate}[label=\textup{(\roman*)}]
\item $\C$ is \emph{MDS} if $k=m(n-d+1)$, i.e., $|\C|=|\mathbb K|^{n-d+1}$.
\item $\C$ is \emph{QMDS} if $m\nmid k$ and $d=n-\lceil k/m\rceil+1$.
\item $\C$ is \emph{AMDS} if $d=n-\lceil k/m\rceil$.
\end{enumerate}
\end{definition}

We reserve the term QMDS for fractional dimension $k/m$, whereas in the folded-Hamming terminology of \cite[Definition~9]{Martinez-U} it includes every code attaining the rounded Singleton bound, and in particular the MDS codes. Our AMDS condition measures a defect of one from the rounded bound in both cases; in integral dimension it agrees with the condition $k=m(n-d)$ of \cite[Remark~10]{Martinez-U}.

\begin{theorem}
\label{thm:basic}
Let $\C\leq \mathbb K^n$ be a nonzero $\mathbb F$-additive code of dimension $k$.
For every $1\leq r\leq k$, the following statements hold.
\begin{enumerate}[label=\textup{(\roman*)}]
\item
$\lceil r/m\rceil\leq d_r(\C)\leq n$.

\item
If $r<k$, then $d_r(\C)\leq d_{r+1}(\C)$.

\item
If $r+m\leq k$, then $d_{r+m}(\C)\geq d_r(\C)+1$.

\item
$d_r(\C)\leq n-\lfloor(k-r)/m\rfloor$.
\end{enumerate}
\end{theorem}

\begin{proof}
(i) and (ii) are clear.

(iii) Take an $(r+m)$-dimensional $\D$ with $\wt(\D)=d_{r+m}(\C)$ and $i\in\supp(\D)$. The coordinate map $\varphi_i:\D\to \mathbb K$ has rank at most $m$, so $\dim_{\mathbb F}\ker\varphi_i\geq r$. An $r$-dimensional $\E\leq\ker\varphi_i$ has $\supp(\E)\subseteq\supp(\D)\setminus\{i\}$, whence $d_r(\C)\leq d_{r+m}(\C)-1$.

(iv) Put $u=\lfloor(k-r)/m\rfloor$, so $0\leq u\leq n$, and let $T\subseteq[n]$ with $|T|=u$.
The map $\pi_T|_\C$ has rank at most $mu\leq k-r$, so its kernel has dimension at least $r$, and an $r$-dimensional subspace of the kernel is supported in $[n]\setminus T$.
\end{proof}

Unlike classical generalized weights, additive weights need not increase strictly: by Theorem~\ref{thm:basic}\textup{(iii)}, strict growth is only guaranteed after a shift by $m$, and, for $\mathbb K$-linear codes, Proposition~\ref{prop:linear} gives $d_1=\cdots=d_m$.

We measure how far each generalized weight is from the bound of Theorem~\ref{thm:basic}\textup{(iv)}.

\begin{definition}
\label{def:defects}
For $1\leq r\leq k$, the $r$th generalized Singleton defect of $\C$ is $\Delta_r(\C)=n-\lfloor(k-r)/m\rfloor-d_r(\C)$.
\end{definition}

\begin{definition}
\label{def:r-mds}
Let $\C\leq \mathbb K^n$ be an $\mathbb F$-additive code of dimension $k$ and let $1\leq r\leq k$.
We say that $\C$ is \emph{$r$-MDS} if $\Delta_r(\C)=0$, that is, if the $r$th
generalized Hamming weight attains the generalized Singleton bound of
Theorem~\ref{thm:basic}\textup{(iv)}: $d_r(\C)=n-\lfloor(k-r)/m\rfloor$.
\end{definition}

By Theorem~\ref{thm:basic}\textup{(iv)}, all defects are nonnegative integers. Since $d_1=d(\C)$, we have $\Delta_1(\C)=n-\lceil k/m\rceil+1-d(\C)$, so $\Delta_1(\C)=0$ if and only if $\C$ is MDS or QMDS, and $\Delta_1(\C)=1$ if and only if $\C$ is AMDS. The cardinality defect satisfies $m(n-d+1)-k=m\Delta_1(\C)+m\lceil k/m\rceil-k$.

The defects need not be monotone in $r$, but they are monotone along each residue class modulo $m$.

\begin{proposition}
\label{prop:defect}
If $r\geq1$ and $r+m\leq k$, then $\Delta_{r+m}(\C)\leq\Delta_r(\C)$. Hence, for $1\leq j\leq\min\{m,k\}$, the sequence $\Delta_j,\Delta_{j+m},\Delta_{j+2m},\ldots$, with indices at most $k$, is non-increasing.
\end{proposition}

\begin{proof}
By Theorem~\ref{thm:basic}\textup{(iii)}, $d_{r+m}\geq d_r+1$, and $\lfloor(k-r-m)/m\rfloor=\lfloor(k-r)/m\rfloor-1$. Therefore $\Delta_{r+m}=n-\lfloor(k-r)/m\rfloor+1-d_{r+m}\leq n-\lfloor(k-r)/m\rfloor-d_r=\Delta_r$.
\end{proof}

In particular, an $r$-MDS code with $r+m\leq k$ is also $(r+m)$-MDS. Since $0\leq\Delta_{1+tm}\leq\Delta_1$, MDS and QMDS codes have $\Delta_{1+tm}=0$, and AMDS codes have $\Delta_{1+tm}\in\{0,1\}$, for every $t\geq0$ with $1+tm\leq k$. For $\mathbb K$-linear codes, the defects are the classical ones: if $\C$ has $\mathbb K$-dimension $t$ and $r=(s-1)m+j$ with $1\leq s\leq t$ and $1\leq j\leq m$, then $d_r=\delta_s$ by Proposition~\ref{prop:linear} and $\lfloor(mt-r)/m\rfloor=t-s$, so $\Delta_r(\C)=n-t+s-\delta_s(\C)=\Delta_s^{\mathrm{cl}}(\C)$.

In terms of the subspaces $U_i$ of Proposition~\ref{prop:projective-support-equivalence}, $\Delta_r$ is the maximum number of $U_i$ contained in a subspace of dimension $k-r$, minus $\lfloor(k-r)/m\rfloor$.

\begin{proposition}
\label{prop:geometric-defects}
With the notation of Proposition~\ref{prop:projective-support-equivalence}, let $U_1,\ldots,U_n\leq \mathbb F^k$ be the column spaces of the coordinate blocks of an $\mathbb F$-expanded generator matrix of $\C$. For $1\leq r\leq k$,
\[\Delta_r(\C)=\max\Bigl\{|T|:T\subseteq[n],\ \dim_{\mathbb F}\Bigl(\sum_{i\in T}U_i\Bigr)\leq k-r\Bigr\}-\Bigl\lfloor\frac{k-r}{m}\Bigr\rfloor.\]
In particular, putting $u=\lfloor(k-r)/m\rfloor$, which satisfies $u\leq n-1$ because $k-r\leq mn-1$, so that subsets of size $u+1$ exist, the code $\C$ is $r$-MDS if and only if every subset $T\subseteq[n]$ of size $u+1$ satisfies $\dim_{\mathbb F}(\sum_{i\in T}U_i)\geq k-r+1$.
When $k=m\beta$ and $r=1+(i-1)m$ with $1\leq i\leq\beta$, $\C$ is $r$-MDS if and only if every $\beta-i+1$ subspaces among $U_1,\ldots,U_n$ each have dimension $m$ and form a direct sum.
\end{proposition}

\begin{proof}
For $H\leq \mathbb F^k$, one has $U_i\leq H$ for all $i\in T$ if and only if $\sum_{i\in T}U_i\leq H$. Such a subspace $H$ of codimension $r$, that is, of dimension $k-r$, exists if and only if $\dim_{\mathbb F}(\sum_{i\in T}U_i)\leq k-r$. By Proposition~\ref{prop:projective-support-equivalence}, $n-d_r(\C)$ is the maximum size of such a subset $T$, which gives the formula for $\Delta_r(\C)$. Consequently, $\Delta_r(\C)=0$ if and only if no subset $T$ of size $u+1$ has $\dim_{\mathbb F}(\sum_{i\in T}U_i)\leq k-r$. Finally, when $k=m\beta$ and $r=1+(i-1)m$, one has $u=\beta-i$ and $k-r+1=m(\beta-i+1)=m(u+1)$; since $\dim_{\mathbb F} U_i\leq m$ for each $i$, a sum of $u+1$ subspaces $U_i$ has dimension at least $m(u+1)$ if and only if each of them has dimension $m$ and their sum is direct.
\end{proof}

\section{Dually AMDS additive codes}
\label{sec:dually-amds}

Let $q=|\mathbb F|$, $Q=q^m$, and let $\C\leq \mathbb K^n$ be an $\mathbb F$-additive code of dimension $k$ with $0<k<mn$. Write $d=d_1(\C)$, $d'=d_1(\C^{\perp_\sigma})$, and $k=m\beta+b$ with $\beta=\lfloor k/m\rfloor$, $0\leq b<m$. By Definition~\ref{def:defects}, $\C$ is AMDS if and only if $\Delta_1(\C)=1$.

When $m\mid k$, MDS codes are closed under duality.

\begin{lemma}[{\cite[Theorem~19]{BallLavrauwPopatia},
\cite[Theorem~3.3]{YadavSharma}}]
\label{lem:mds-dual}
Let $m\mid k$. Then $\C$ is MDS if and only if
$\C^{\perp_\sigma}$ is MDS.
\end{lemma}

We now consider the analogous property one step below the Singleton bound.

\begin{definition}
\label{def:dually-amds-additive}
An $\mathbb F$-additive code $\C\leq \mathbb K^n$ is \emph{dually AMDS} if both $\C$ and $\C^{\perp_\sigma}$ are AMDS, i.e., $\Delta_1(\C)=\Delta_1(\C^{\perp_\sigma})=1$.
\end{definition}

Dually AMDS codes are characterized by the two minimum distances.

\begin{proposition}
\label{prop:dually-amds-additive-parameters}
With the notation above:
\begin{enumerate}[label=\textup{(\roman*)}]
\item If $m\mid k$, the following are equivalent: \textup{(a)} $\C$ is dually AMDS; \textup{(b)} $d=n-\beta$ and $d'=\beta$; \textup{(c)} $d+d'=n$.
\item If $m\nmid k$, the following are equivalent: \textup{(a)} $\C$ is dually AMDS; \textup{(b)} $d=n-\beta-1$ and $d'=\beta$; \textup{(c)} $d+d'=n-1$, $d<n-\beta$ and $d'<\beta+1$.
\end{enumerate}
In particular, if $\C$ is dually AMDS, then $d+d'=n$ if $m\mid k$ and $d+d'=n-1$ if $m\nmid k$, and $\beta\geq1$, hence $k\geq m$.
\end{proposition}

\begin{proof}
Put $\Delta=\Delta_1(\C)$, $\Delta'=\Delta_1(\C^{\perp_\sigma})$. Since $\dim_{\mathbb F}\C^{\perp_\sigma}=mn-k$ and $\lceil(mn-k)/m\rceil=n-\beta$, we get $\Delta=n-\lceil k/m\rceil+1-d$ and $\Delta'=\beta+1-d'$.

(i) If $m\mid k$, then $\Delta=n-\beta+1-d$, so $\Delta=\Delta'=1$ if and only if $d=n-\beta$, $d'=\beta$; thus (a)$\Leftrightarrow$(b), and (b)$\Rightarrow$(c). Conversely, if $d+d'=n$, then $\Delta+\Delta'=2$. Neither is zero: if $\Delta=0$, then $\C$ is MDS, so $\C^{\perp_\sigma}$ is MDS by Lemma~\ref{lem:mds-dual}, giving $\Delta'=0$ and $\Delta+\Delta'=0\neq2$; the same argument applies if $\Delta'=0$, since $(\C^{\perp_\sigma})^{\perp_\sigma}=\C$. Hence $\Delta=\Delta'=1$.

(ii) If $m\nmid k$, then $\lceil k/m\rceil=\beta+1$, $\Delta=n-\beta-d$, $\Delta'=\beta+1-d'$, so (a)$\Leftrightarrow$(b), and (b)$\Rightarrow$(c). Conversely, under (c) we have $\Delta+\Delta'=n+1-(d+d')=2$, and the strict inequalities exclude the pairs $(0,2)$ and $(2,0)$, so $\Delta=\Delta'=1$.

Finally, $d'=\beta$ in both cases; since $\C^{\perp_\sigma}\neq0$, $d'\geq1$, so $\beta\geq1$.
\end{proof}

For $0\leq i\leq n$, let $A_i=|\{c\in\C:\wt(c)=i\}|$ and $A_i^{\perp_\sigma}=|\{z\in\C^{\perp_\sigma}:\wt(z)=i\}|$. We use the convention $\binom{u}{v}=0$ if $v<0$ or $v>u$.

\begin{proposition}[\cite{Huffman,Martinez-U}]
\label{prop:binomial-moments}
For $0\leq s\leq n$,
\[\sum_{i=0}^{n-s}\binom{n-i}{s}A_i=\frac{|\C|}{Q^s}\sum_{j=0}^{s}\binom{n-j}{s-j}A_j^{\perp_\sigma}.\]
In particular, if $0\leq s\leq d'-1$, then $\sum_{i=0}^{n-s}\binom{n-i}{s}A_i=\frac{|\C|}{Q^s}\binom{n}{s}$.
\end{proposition}

The binomial-moment identity also holds for the right orthogonal $\C^{\perp_B}$ associated with any coordinatewise non-degenerate bilinear form $B$ as in Remark~\ref{rem:general-forms}. For each $s$-subset $S\subseteq[n]$, Proposition~\ref{prop:puncture} gives $|\C([n]\setminus S)|=Q^{-s}|\C|\,|\C^{\perp_B}(S)|$, and summing over all such $S$ gives the identity, because a word of weight $i$ in $\C$ vanishes on $\binom{n-i}{s}$ such sets and the support of a word of weight $j\leq s$ in $\C^{\perp_B}$ is contained in $\binom{n-j}{s-j}$ of them.

The next theorem gives a general determination result for the Hamming
weight distribution, which will also be used for dually
AMDS additive codes. The result was proved for additive codes in
\cite[Theorem~6]{Martinez-U}, using
essentially the same proof as for linear Hamming-metric codes and
rank-metric codes in
\cite{FaldumWillems,deLaCruzGorlaLopezRavagnani}, based on binomial
moments and matrix inversion.
\begin{theorem}[\cite{Martinez-U}]
\label{thm:additive-hamming-distribution}
Let $\C\leq \mathbb K^n$ be an $\mathbb F$-additive code, $d=d_1(\C)$, $d'=d_1(\C^{\perp_\sigma})$, $\delta=1$ if $\C$ is MDS and $\delta=0$ otherwise. Assume $d+d'\leq n+2$. Then $n,Q,|\C|,d,d'$ and $A_d,\ldots,A_{n-d'+\delta}$ determine the whole weight distribution. Precisely, with $h=d'-1-\delta$, for $0\leq s\leq h$,
\[A_{n-s}=\sum_{r=s}^{h}(-1)^{r-s}\binom{r}{s}\Bigl[\binom{n}{r}\bigl(|\C|Q^{-r}-1\bigr)-\sum_{u=d}^{n-d'+\delta}\binom{n-u}{r}A_u\Bigr].\]
\end{theorem}

For dually AMDS codes, Theorem~\ref{thm:additive-hamming-distribution} leaves only one or two free coefficients.

\begin{theorem}
\label{thm:dually-amds-additive-distribution}
Let $\C\leq \mathbb K^n$ be a dually AMDS $\mathbb F$-additive code of dimension $k=\beta m+b$, $0\leq b<m$, with $|\mathbb F|=q$, $[\mathbb K:\mathbb F]=m$.

\begin{enumerate}[label=\textup{(\roman*)}]
\item If $m\mid k$, then $d=n-\beta$, $d'=\beta$, and for $r=1,\ldots,n-d$,
\[\begin{aligned}A_{d+r}(\C)={}&\binom{n}{d+r}\sum_{j=0}^{r-1}(-1)^j\binom{d+r}{j}\bigl(q^{m(r-j)}-1\bigr)\\&+(-1)^r\binom{n-d}{r}A_d(\C).\end{aligned}\]
Hence the weight distribution of $\C$ is determined by $n,m,q,k$ and $A_d(\C)$.

\item If $m\nmid k$, then $d=n-\beta-1$, $d'=\beta$, and for $r=2,\ldots,n-d$,
\[\begin{aligned}A_{d+r}(\C)={}&\binom{n}{d+r}\sum_{j=0}^{r-2}(-1)^j\binom{d+r}{j}\bigl(q^{b+m(r-1-j)}-1\bigr)\\&+(-1)^{r-1}\Bigl[(r-1)\binom{n-d}{r}A_d(\C)+\binom{n-d-1}{r-1}A_{d+1}(\C)\Bigr].\end{aligned}\]
Hence the weight distribution of $\C$ is determined by $n,m,q,k,A_d(\C)$ and $A_{d+1}(\C)$.

\end{enumerate}
Here $A_0=1$ and $A_i=0$ for $1\leq i<d$.
\end{theorem}

\begin{proof}
By Proposition~\ref{prop:dually-amds-additive-parameters}, $d'=\beta$ and $d+d'\in\{n,n-1\}$, and $\C$ is not MDS. Substituting $|\C|=q^k$ and $d'=\beta$ in Theorem~\ref{thm:additive-hamming-distribution} with $s=n-d-r$, and evaluating the inner sums by means of $\binom{t}{s}\binom{n-i}{t}=\binom{n-i}{s}\binom{n-i-s}{t-s}$ and $\sum_{j=0}^{l}(-1)^j\binom{a}{j}=(-1)^l\binom{a-1}{l}$, one obtains the stated formulas. Only $A_d$ remains in the last sum when $m\mid k$, and only $A_d$ and $A_{d+1}$ when $m\nmid k$.
\end{proof}

Conversely, the dually AMDS property can be read from one relation between $A_d$ and the dual weight distribution.

\begin{theorem}
\label{thm:dually-amds-characterization}
Let $\C\leq \mathbb K^n$ be an $\mathbb F$-additive AMDS code with $|\C|=q^k$, $k=m\beta+b$, $0\leq b<m$, $\beta\geq1$, and $d=d_1(\C)$. Then:
\begin{enumerate}[label=\textup{(\roman*)}]
\item If $m\nmid k$, $\C$ is dually AMDS if and only if $A_\beta^{\perp_\sigma}\neq0$ and
\[A_d=(q^{b-m}-1)\binom{n}{\beta+1}+q^{b-m}\Bigl((n-\beta)A_\beta^{\perp_\sigma}+A_{\beta+1}^{\perp_\sigma}\Bigr).\]
\item If $m\mid k$, $\C$ is dually AMDS if and only if $A_\beta^{\perp_\sigma}\neq0$ and $A_d(\C)=A_\beta^{\perp_\sigma}$. In that case $\beta=d'$, so the condition reads $A_d(\C)=A_{d'}(\C^{\perp_\sigma})$.
\end{enumerate}
\end{theorem}

\begin{proof}
Suppose $m\nmid k$. Since $\C$ is AMDS, $d=n-\beta-1$, and $d\geq1$ because $\C\neq0$; hence $\beta+1\leq n-1$, so
Proposition~\ref{prop:binomial-moments} may be applied with $s=\beta+1$, and the indices $i=0$ and $i=d$ are
distinct. The only possibly nonzero terms of $\sum_{i\leq n-\beta-1}\binom{n-i}{\beta+1}A_i$ are $i=0$ and $i=d$, so
\[\binom{n}{\beta+1}+A_d=q^{b-m}\sum_{j=0}^{\beta+1}\binom{n-j}{\beta+1-j}A_j^{\perp_\sigma}.\]
Separating $j=0,\beta,\beta+1$, which are distinct because $\beta\geq1$,
\[\begin{aligned}A_d={}&(q^{b-m}-1)\binom{n}{\beta+1}+q^{b-m}\bigl((n-\beta)A_\beta^{\perp_\sigma}+A_{\beta+1}^{\perp_\sigma}\bigr)\\&+q^{b-m}\sum_{j=1}^{\beta-1}\binom{n-j}{\beta+1-j}A_j^{\perp_\sigma}.\end{aligned}\]
If $\C$ is dually AMDS, then $d'=\beta$, so the last sum vanishes and $A_\beta^{\perp_\sigma}\neq0$. Conversely, if the stated identity holds, the last sum is zero; its terms are nonnegative with positive binomial coefficients, so $A_j^{\perp_\sigma}=0$ for $1\leq j<\beta$. With $A_\beta^{\perp_\sigma}\neq0$, we get $d'=\beta$, and $\C$ is dually AMDS by Proposition~\ref{prop:dually-amds-additive-parameters}\textup{(ii)}.

Suppose $m\mid k$. Since $\C$ is AMDS, $d=n-\beta\geq1$, so $\beta\leq n-1$ and Proposition~\ref{prop:binomial-moments} may be applied with $s=\beta$; again $i=0$ and $i=d$ are distinct, and the only possibly nonzero terms of $\sum_{i\leq n-\beta}\binom{n-i}{\beta}A_i$ are $i=0$ and $i=d$. Using $|\C|/Q^{\beta}=q^{k-m\beta}=1$, we obtain
\[\binom{n}{\beta}+A_d=\sum_{j=0}^{\beta}\binom{n-j}{\beta-j}A_j^{\perp_\sigma}=\binom{n}{\beta}+A_\beta^{\perp_\sigma}+\sum_{j=1}^{\beta-1}\binom{n-j}{\beta-j}A_j^{\perp_\sigma},\]
and hence
\[A_d=A_\beta^{\perp_\sigma}+\sum_{j=1}^{\beta-1}\binom{n-j}{\beta-j}A_j^{\perp_\sigma}.\]
If $\C$ is dually AMDS, then $d'=\beta$, so the last sum vanishes, $A_d=A_\beta^{\perp_\sigma}$, and $A_\beta^{\perp_\sigma}=A_{d'}(\C^{\perp_\sigma})\neq0$. Conversely, if $A_d=A_\beta^{\perp_\sigma}$, the last sum is zero and, as before, $A_j^{\perp_\sigma}=0$ for $1\leq j<\beta$. With $A_\beta^{\perp_\sigma}\neq0$, we get $d'=\beta$, and $\C$ is dually AMDS by Proposition~\ref{prop:dually-amds-additive-parameters}\textup{(i)}.
\end{proof}

For AMDS codes we shall also use the following bound, which is the specialization of \cite[Theorem~9]{BallLavrauwPopatia} in which the auxiliary integer equals two. If $\C$ is an AMDS
additive code with $k>m$, $c=\lceil k/m\rceil$ and $k=m(c-1)+r$ with $1\leq r\leq m$, then $n=c+d$ and
\begin{equation}\label{eq:amds-fractional-length}
 d\leq \left\lfloor\frac{2q^r(Q-1)}{q^r-1}\right\rfloor .
\end{equation}

We now show that dually AMDS additive codes arise inside $\mathbb K$-linear MDS codes and that many of them are not $\mathbb K$-linear. The construction takes $\mathbb F$-subcodes of codimension $m$ of a $\mathbb K$-linear MDS code, and the property is controlled by a transversality condition.

For an $\mathbb F$-subspace $\mathcal M\leq \mathbb K^n$ and $S\subseteq[n]$, write $\mathcal M(S)=\mathcal M\cap \mathbb K^S$.

\begin{definition}
\label{def:transversal}
Let $\mathcal M\leq \mathbb K^n$ be an $\mathbb F$-subspace and let $\C,\mathcal D\leq\mathcal M$ be $\mathbb F$-subspaces. We say that $\C$ and $\mathcal D$ are \emph{transversal in $\mathcal M$} if $\C+\mathcal D=\mathcal M$, or equivalently, $\dim_{\mathbb F}(\C\cap\mathcal D)=\dim_{\mathbb F}\C+\dim_{\mathbb F}\mathcal D-\dim_{\mathbb F}\mathcal M$.
\end{definition}

\begin{theorem}
\label{thm:transversal-subcodes}
Let $\mathcal M\leq \mathbb K^n$ be a $\mathbb K$-linear MDS code of $\mathbb K$-dimension $\beta+1$ with $1\leq\beta\leq n-1$,
and let $\C\leq\mathcal M$ be an $\mathbb F$-subspace with $\dim_{\mathbb F}\C=m\beta$. The following are equivalent:
\begin{enumerate}[label=\textup{(\roman*)}]
\item $\C$ is transversal in $\mathcal M$ to $\mathcal M(S)$ for every $S\subseteq[n]$ with $|S|=n-\beta+1$;
\item $d_1(\C^{\perp_\sigma})\geq\beta$;
\item $\C$ is either MDS or dually AMDS.
\end{enumerate}
\end{theorem}

\begin{proof}
Let $S\subseteq[n]$ with $|S|=n-\beta+1$ and put $T=[n]\setminus S$, so $|T|=\beta-1$. Since $\mathcal M$ is MDS of $\mathbb K$-dimension $\beta+1$ and $|T|=\beta-1\leq\beta+1$, the set $T$ is contained in an information set, so $\pi_T\colon\mathcal M\to \mathbb K^T$ is surjective and $\dim_{\mathbb K}\mathcal M(S)=2$. Hence $\dim_{\mathbb F}\mathcal M(S)=2m$. Since $\C\leq\mathcal M$, we have $\C\cap\mathcal M(S)=\C\cap \mathbb K^S=\C(S)$, and $\dim_{\mathbb F}\C+\dim_{\mathbb F}\mathcal M(S)-\dim_{\mathbb F}\mathcal M=m\beta+2m-m(\beta+1)=m$. Therefore $\C$ is transversal to $\mathcal M(S)$ if and only if $\dim_{\mathbb F}\C(S)=m$. By Proposition~\ref{prop:puncture}, $\dim_{\mathbb F}\C(S)=m\beta-m(\beta-1)+\dim_{\mathbb F}\C^{\perp_\sigma}(T)=m+\dim_{\mathbb F}\C^{\perp_\sigma}(T)$, so $\C$ is transversal to $\mathcal M(S)$ if and only if $\C^{\perp_\sigma}(T)=\{0\}$. Since the words of $\C^{\perp_\sigma}$ of weight at most $\beta-1$ are those lying in some $\C^{\perp_\sigma}(T)$ with $|T|=\beta-1$, this gives \textup{(i)}$\Leftrightarrow$\textup{(ii)}. For $\beta=1$, we have $T=\emptyset$, and both conditions hold trivially because $\C^{\perp_\sigma}\neq0$.

\textup{(ii)}$\Rightarrow$\textup{(iii)}. Since $\beta\leq n-1$, $\dim_{\mathbb F}\C^{\perp_\sigma}=m(n-\beta)>0$. Since $\C\leq\mathcal M$, $d_1(\C)\geq d_1(\mathcal M)=n-\beta$. By the Singleton bound, $d_1(\C)\leq n-\beta+1$ and $d_1(\C^{\perp_\sigma})\leq\beta+1$. If $d_1(\C)=n-\beta+1$, then $\C$ is MDS. Otherwise $d_1(\C)=n-\beta$, so $\C$ is not MDS, and by Lemma~\ref{lem:mds-dual} neither is $\C^{\perp_\sigma}$; hence $d_1(\C^{\perp_\sigma})=\beta$, and $\C$ is dually AMDS by Proposition~\ref{prop:dually-amds-additive-parameters}\textup{(i)}.

\textup{(iii)}$\Rightarrow$\textup{(ii)}. If $\C$ is MDS, then $\C^{\perp_\sigma}$ is MDS by Lemma~\ref{lem:mds-dual}, so $d_1(\C^{\perp_\sigma})=\beta+1$. If $\C$ is dually AMDS, then $d_1(\C^{\perp_\sigma})=\beta$ by Proposition~\ref{prop:dually-amds-additive-parameters}\textup{(i)}.
\end{proof}

Condition~\textup{(i)} of Theorem~\ref{thm:transversal-subcodes} does not require $\C$ to be $\mathbb K$-linear. Such codes $\mathcal M$ exist, for instance, whenever $n\leq q^m+1$, by Reed--Solomon codes and their extensions.

Transversal subcodes need not exist. Take $n=2Q+3$ and $\beta=n-2$, and let $\mathcal M$ be the single-parity-check
code $\{x\in\mathbb K^n:\sum_i x_i=0\}$, which is an $[n,n-1,2]_Q$ MDS
code. If $\mathcal M$ contained a transversal subcode $\C$ of
$\mathbb F$-dimension $m\beta$, then
$D=\C^{\perp_\sigma}$ would have dimension $2m$ and, by Theorem~\ref{thm:transversal-subcodes},
$d_1(D)\geq n-2$.
At each coordinate, the projection $D\to\mathbb K$ has a kernel of
dimension at least $m$, so at least $Q-1$ nonzero words of $D$ vanish
there, while each of the $Q^2-1$ nonzero words of $D$ vanishes in at most two
coordinates. Counting the pairs formed by a nonzero word and one of its
zero coordinates gives $n(Q-1)\leq2(Q^2-1)$, which contradicts $n=2Q+3$.

In generalized Reed--Solomon codes, on the other hand, such subcodes always exist. Suppose that $m>1$, $1\leq\beta\leq n-1$ and $\mathcal M$ is a generalized
Reed--Solomon code of dimension $\beta+1$ over $\mathbb K$, where we allow
evaluation at infinity, so that $n\leq Q+1$. We construct a dually AMDS
$\mathbb F$-subcode of $\mathcal M$ of dimension $m\beta$ that is not
$\mathbb K$-linear; related constructions of additive generalized and twisted
Reed--Solomon codes can be found in \cite{YadavSharma}.

We represent $\mathcal M$ by evaluations of homogeneous binary forms of
degree $\beta$ at $n$ distinct points of $\mathbb P^1(\mathbb K)$,
with a fixed representative and a nonzero multiplier at each point.
If $\beta\geq2$, we choose an irreducible homogeneous quadratic $h$ over
$\mathbb K$. The words obtained by evaluating $hg$, as $g$ runs over
the forms of degree $\beta-2$, form a subcode $D$ of $\mathcal M$, and
since $h$ does not vanish at any evaluation point, $D$ is
itself a generalized Reed--Solomon code of $\mathbb K$-dimension $\beta-1$ and
distance $n-\beta+2$. When $\beta=1$, we take $D=\{0\}$.

Let $w$ be a word of minimum weight $n-\beta$ in $\mathcal M$. Then $w\notin D$,
and we can choose coordinates in the two-dimensional $\mathbb K$-space
$\mathcal M/D$ so that $w+D=(1,0)$. In these coordinates, let $L=\{(x,x^q-x):x\in\mathbb K\}$, an $\mathbb F$-space of dimension $m$ whose intersection with
$\mathbb K(1,0)$ is $\mathbb F(1,0)$; in particular, $L$ contains $(1,0)$ and is
not $\mathbb K$-linear. Let $\C$ be the preimage of $L$ under
$\mathcal M\to\mathcal M/D$. Then $\dim_{\mathbb F}\C=m(\beta-1)+m=m\beta$,
and $\C$ is not $\mathbb K$-linear because its quotient by $D$ is $L$.
Since $w\in\C\leq\mathcal M$, the minimum distance of $\C$ is $n-\beta$.
Finally, $D$ projects onto $\mathbb K^T$ for every set $T$ of
$\beta-1$ coordinates, also for $T=\emptyset$ when $\beta=1$, and therefore
so does $\C$. Proposition~\ref{prop:puncture} then gives
$d_1(\C^{\perp_\sigma})\geq\beta$, and by
Theorem~\ref{thm:transversal-subcodes} the code $\C$ is transversal and
dually AMDS.

\section{Near-MDS additive codes}
\label{sec:nmds}

In classical coding theory, that is, for $m=1$ and $k\geq2$, NMDS codes were introduced in \cite{DodunekovLandjev}; they are characterized by $\delta_1(\C)=n-k$ and $\delta_2(\C)=n-k+2$. In other words, a linear code $\C$ is NMDS if and only if it is AMDS and $2$-MDS in the sense of Definition~\ref{def:r-mds}, the second generalized Hamming weight attaining the generalized Singleton bound $\delta_2\leq n-k+2$. A classical theorem states that a linear code is NMDS if and only if both $\C$ and $\C^\perp$ are AMDS, that is, if and only if $\C$ is dually AMDS.

The NMDS property is a condition on the generalized weights $d_1(\C)$ and $d_{1+m}(\C)$ of $\C$ alone, while the dually AMDS property is a condition on $d_1(\C)$ and $d_1(\C^{\perp_\sigma})$; for linear codes they coincide by the theorem just quoted. In this section, we define NMDS additive codes by means of the generalized Singleton defects, prove the equivalence for $k=m\beta$ with $\beta\geq2$, and give examples of fractional dimension in which the two properties differ. For $m>1$, the role of the second weight $d_2$ is played by $d_{m+1}$, as explained after Theorem~\ref{thm:basic}, and, accordingly, the relevant defects are $\Delta_1$ and $\Delta_{1+m}$.

In this section, $\C\leq \mathbb K^n$ is an $\mathbb F$-additive code of dimension $k=m\beta+b$, with $0\leq b<m$ and $0<k<mn$. When discussing the NMDS property, we assume $k>m$, so that $d_{m+1}(\C)$ is defined. We write $d=d_1(\C)$, $d'=d_1(\C^{\perp_\sigma})$ and $\alpha_s=\alpha_s(\C)$ for the anticode profile of Section~\ref{sec:weights}.

\begin{definition}
\label{def:nmds}
Let $\C\leq \mathbb K^n$ be an $\mathbb F$-additive code of dimension $k>m$. We say that $\C$ is
\emph{near-MDS} (NMDS) if $\Delta_1(\C)=1$ and $\Delta_{1+m}(\C)=0$, i.e., if $\C$ is
AMDS and $(m{+}1)$-MDS in the sense of Definition~\ref{def:r-mds}.
\end{definition}

For $m=1$, one has $\Delta_{1+m}=\Delta_2$, and Definition~\ref{def:nmds} is the definition of \cite{DodunekovLandjev}. For $\mathbb K$-linear codes of $\mathbb K$-dimension $t\geq2$, the remark after Proposition~\ref{prop:defect} gives $\Delta_1=\Delta_1^{\mathrm{cl}}$ and $\Delta_{1+m}=\Delta_2^{\mathrm{cl}}$, so $\C$ is NMDS as an additive code if and only if it is NMDS in the classical sense. Since the NMDS property is defined through the weights of $\C$ only, it makes sense for every $k>m$, whether or not $m$ divides $k$.

If $\C$ is NMDS, then $\Delta_1(\C)=1$ and, by Proposition~\ref{prop:defect}, $\Delta_{1+tm}(\C)=0$ for every $t\geq1$ with $1+tm\leq k$, so the defect sequence along the residue class of $1$ modulo $m$ is $(1,0,\ldots,0)$. Conversely, for an AMDS code, the sequence $(\Delta_{1+tm})_{t\ge0}$ is non-increasing by
Proposition~\ref{prop:defect}, starts at $\Delta_1=1$ and takes values in $\{0,1\}$; it is
therefore determined by the first index $t_0\ge1$ with $\Delta_{1+t_0m}=0$, if there is one, and $\C$ is NMDS
if and only if $t_0=1$.

For $m>1$, the classical condition $\Delta_2(\C)=0$ is not the right one, since the defects are only monotone along $\Delta_1,\Delta_{1+m},\ldots$ by Proposition~\ref{prop:defect}; for instance, the dual of the code $\C_2$ in Example~\ref{ex:independence} is NMDS and dually AMDS but has $\Delta_2=2$.

The $(1+(i-1)m)$-MDS property is controlled by a single weight of the dual.

\begin{theorem}
\label{thm:r-mds-dual}
Let $\C\leq \mathbb K^n$ be an $\mathbb F$-additive code of dimension $k$ with $0<k<mn$. Put
$c=\lceil k/m\rceil$ and $j_0=mc-k+1$, so that $j_0=1$ if $m\mid k$ and
$j_0=m-b+1$ if $k=m\beta+b$ with $0<b<m$. Let $1\leq i\leq c$ and $r=1+(i-1)m$.
Then $\C$ is $r$-MDS if and only if $j_0>mn-k$ or $d_{j_0}(\C^{\perp_\sigma})>c-i+1$.
\end{theorem}

\begin{proof}
Put $t=c-i+1$. Since $\lfloor(k-r)/m\rfloor=c-i$, the
generalized Singleton bound of Theorem~\ref{thm:basic}\textup{(iv)} reads $d_r(\C)\leq n-t+1$,
so $\C$ is $r$-MDS if and only if $d_r(\C)>n-t$, that is, by
Proposition~\ref{prop:weights-from-anticode-profile}, if and only if
$\alpha_{n-t}(\C)\leq r-1$. By Proposition~\ref{prop:anticode-profile-duality}, $\alpha_{n-t}(\C)=k-mt+\alpha_t(\C^{\perp_\sigma})$, so $\C$ is $r$-MDS if and only if $\alpha_t(\C^{\perp_\sigma})\leq j_0-1$. If $j_0>mn-k=\dim_{\mathbb F}\C^{\perp_\sigma}$ this always holds, and
otherwise, by Proposition~\ref{prop:weights-from-anticode-profile}, it is equivalent to
$d_{j_0}(\C^{\perp_\sigma})>t$.
\end{proof}

In particular, if $m\mid k$, then $c=\beta$ and $j_0=1$, so $\C$ is $r$-MDS if and only if $d_1(\C^{\perp_\sigma})\geq\beta-i+2$, and if $k=m\beta+b$ with $0<b<m$, then $\C$ is $r$-MDS if and only if $m-b+1>mn-k$ or $d_{m-b+1}(\C^{\perp_\sigma})\geq\beta-i+3$. The case $i=2$ with $m\mid k$ reads as follows.

\begin{corollary}
\label{thm:mplus1-dual}
Let $k=m\beta$ with $2\leq\beta\leq n-1$. Then $\C$ is $(m{+}1)$-MDS if and only if $d'\geq\beta$. In that case, $d'\in\{\beta,\beta+1\}$, and $d'=\beta+1$ if and only if $\C$ is MDS, while $d'=\beta$ if and only if $\C^{\perp_\sigma}$ is AMDS.
\end{corollary}

\begin{proof}
The first statement is Theorem~\ref{thm:r-mds-dual} with $i=2$. The Singleton bound for $\C^{\perp_\sigma}$ gives $d'\leq\beta+1$, with equality if and only if $\C^{\perp_\sigma}$, or equivalently $\C$ by Lemma~\ref{lem:mds-dual}, is MDS, and $d'=\beta$ is the AMDS condition for $\C^{\perp_\sigma}$.
\end{proof}

For $m=1$, this is the classical fact that $\delta_2(\C)=n-k+2$ if and only if $d(\C^\perp)\geq k$.

For an NMDS code, a second weight of the dual is determined, and for an AMDS code the minimum distance alone determines all the dual weights beyond a certain index.

\begin{theorem}
\label{thm:nmds-dual-weights}
Let $\C\leq\mathbb K^n$ be an AMDS additive code of dimension $0<k<mn$. Put $c=\lceil k/m\rceil$ and $j_0=mc-k+1$.
\begin{enumerate}[label=\textup{(\roman*)}]
\item If $k>m$ and $\C$ is NMDS, then $d_{j_0}(\C^{\perp_\sigma})=c$.
\item For every integer $j$ with $m(c+1)-k<j\leq mn-k$, we have $d_j(\C^{\perp_\sigma})=\lceil(k+j)/m\rceil$. In particular, $d_{j_0+m}(\C^{\perp_\sigma})=c+2$ whenever $j_0+m\leq mn-k$, which happens if and only if $d_1(\C)\geq2$.
\end{enumerate}
\end{theorem}

\begin{proof}
(i) Since $d_1(\C)=n-c\geq1$, we have $j_0\leq mn-k$. As $\C$ is $(1+m)$-MDS but not $1$-MDS, Theorem~\ref{thm:r-mds-dual} with $i=2$ and $i=1$ gives $c-1<d_{j_0}(\C^{\perp_\sigma})\leq c$.

(ii) For $c+1\leq s\leq n$, we have $n-s<d_1(\C)$, so $\alpha_{n-s}(\C)=0$, and Proposition~\ref{prop:anticode-profile-duality} gives $\alpha_s(\C^{\perp_\sigma})=ms-k$. For $j>m(c+1)-k=\alpha_{c+1}(\C^{\perp_\sigma})$, the least $s$ with $\alpha_s(\C^{\perp_\sigma})\geq j$ is therefore $\lceil(k+j)/m\rceil$, which is $d_j(\C^{\perp_\sigma})$ by Proposition~\ref{prop:weights-from-anticode-profile}. The index $j_0+m=m(c+1)-k+1$ is at most $mn-k$ if and only if $c\leq n-2$.
\end{proof}

We now compare the two properties.

\begin{theorem}
\label{thm:nmds-dually-amds}
Let $\C\leq \mathbb K^n$ be an $\mathbb F$-additive code of dimension $k=m\beta$ with $\beta\geq2$. Then $\C$ is NMDS if and only if $\C$ is dually AMDS. In this case, $d_1(\C)=n-\beta$, $d_{m+1}(\C)=n-\beta+2$ and $d_1(\C^{\perp_\sigma})=\beta$, and, if $\beta\leq n-2$, also $d_{m+1}(\C^{\perp_\sigma})=\beta+2$, so $\C^{\perp_\sigma}$ is NMDS as well.
\end{theorem}

\begin{proof}
If $\C$ is NMDS, Corollary~\ref{thm:mplus1-dual} gives $d'\in\{\beta,\beta+1\}$, and $d'\neq\beta+1$ because $\C$ is not MDS; hence $d'=\beta$ and $\C^{\perp_\sigma}$ is AMDS. Conversely, if $\C$ is dually AMDS, then $d'=\beta$ by Proposition~\ref{prop:dually-amds-additive-parameters}\textup{(i)}, so $\C$ is $(m{+}1)$-MDS by Corollary~\ref{thm:mplus1-dual}, and it is AMDS. The last formulas follow by applying the same argument to $\C^{\perp_\sigma}$, which is dually AMDS of dimension $m(n-\beta)$.
\end{proof}

Theorem~\ref{thm:nmds-dually-amds} is the additive analogue of the classical theorem, and both conditions in the definition of NMDS codes are needed: an AMDS code that is not $(m{+}1)$-MDS has $d'<\beta$, so its dual is not AMDS, and an $(m{+}1)$-MDS code that is not AMDS has $d'\in\{\beta,\beta+1\}$ and $d\neq n-\beta$, so it is not dually AMDS.

In terms of the subspaces $U_i$, NMDS codes with $m\mid k$ have the following description.

\begin{corollary}
\label{cor:geometric-nmds}
Let $\C\leq \mathbb K^n$ be an $\mathbb F$-additive code of dimension $k=m\beta$ with $\beta\geq2$, and let $U_1,\ldots,U_n\leq \mathbb F^k$ be the associated subspaces of Proposition~\ref{prop:projective-support-equivalence}. Then $\C$ is NMDS, or equivalently dually AMDS, if and only if:
\begin{enumerate}[label=\textup{(\roman*)}]
\item every hyperplane of $\mathbb F^k$ contains at most $\beta$ of the subspaces $U_1,\ldots,U_n$, and at least one hyperplane contains $\beta$ of them;
\item every $\beta-1$ subspaces among $U_1,\ldots,U_n$ each have dimension $m$ and form a direct sum in $\mathbb F^k$; equivalently, no subspace of codimension $m+1$ in $\mathbb F^k$ contains $\beta-1$ of the subspaces $U_i$.
\end{enumerate}
\end{corollary}

\begin{proof}
This is Proposition~\ref{prop:geometric-defects} with $r=1$ and $r=1+m$.
\end{proof}

For $m\nmid k$, the two properties are described by the anticode profile at two consecutive values.

\begin{corollary}
\label{thm:nmds-general}
Let $\C\leq \mathbb K^n$ be an AMDS $\mathbb F$-additive code of dimension $k=m\beta+b$ with $0<b<m$ and $\beta\geq1$.
\begin{enumerate}[label=\textup{(\roman*)}]
\item $\C^{\perp_\sigma}$ is AMDS if and only if $\alpha_{n-\beta+1}(\C)=m+b$ and $\alpha_{n-\beta}(\C)\geq b+1$.
\item $\C$ is both NMDS and dually AMDS if and only if $\alpha_{n-\beta+1}(\C)=m+b$ and $b+1\leq\alpha_{n-\beta}(\C)\leq m$, if and only if $d_1(\C^{\perp_\sigma})=\beta$ and $d_{m-b+1}(\C^{\perp_\sigma})=\beta+1$.
\end{enumerate}
\end{corollary}

\begin{proof}
(i) By Proposition~\ref{prop:dually-amds-additive-parameters}\textup{(ii)}, $\C^{\perp_\sigma}$ is AMDS if and only if $d'=\beta$, that is, $\alpha_{\beta-1}(\C^{\perp_\sigma})=0$ and $\alpha_\beta(\C^{\perp_\sigma})\geq1$, and by Proposition~\ref{prop:anticode-profile-duality}, $\alpha_{\beta-1}(\C^{\perp_\sigma})=\alpha_{n-\beta+1}(\C)-(m+b)$ and $\alpha_\beta(\C^{\perp_\sigma})=\alpha_{n-\beta}(\C)-b$.

(ii) Since $d_1(\C)=n-\beta-1$, the code is NMDS if and only if $d_{m+1}(\C)=n-\beta+1$, that is, $\alpha_{n-\beta}(\C)\leq m$, and the first equivalence follows from \textup{(i)}. The second follows from Proposition~\ref{prop:dually-amds-additive-parameters}\textup{(ii)}, Theorem~\ref{thm:nmds-dual-weights}\textup{(i)} and Theorem~\ref{thm:r-mds-dual} with $i=2$.
\end{proof}

\begin{theorem}
\label{thm:independence}
Among additive codes with $m\nmid k$, neither the NMDS property nor the dually AMDS property implies the other. For $\mathbb F=\mathbb F_2$ and $\mathbb K=\mathbb F_4$, Example~\ref{ex:independence} gives an NMDS code that is not dually AMDS, a dually AMDS code that is not NMDS, and a code with both properties.
\end{theorem}

The reason for this independence can be seen on the dual. For an AMDS code with $m\nmid k$, being dually AMDS means $d_1(\C^{\perp_\sigma})=\beta$, whereas being NMDS gives $d_{m-b+1}(\C^{\perp_\sigma})=\beta+1$ by Theorem~\ref{thm:nmds-dual-weights}\textup{(i)}, and $m-b+1\geq2$, so the two properties concern different weights of the dual. When $m\mid k$, Corollary~\ref{thm:mplus1-dual} turns both into conditions on $d_1(\C^{\perp_\sigma})$.

\begin{example}
\label{ex:independence}
Let $\mathbb F_4=\mathbb F_2(\omega)$, $\omega^2=\omega+1$, use trace-Euclidean duality, and let $\C_1,\C_2,\C_3\leq\mathbb F_4^4$ be the $\mathbb F_2$-spans of the rows of
\[
\begin{pmatrix}0&\omega&0&\omega^2\\ 1&\omega^2&\omega&\omega^2\\ \omega^2&\omega^2&1&1\end{pmatrix},\quad
\begin{pmatrix}\omega^2&\omega^2&1&\omega^2\\ 1&0&\omega&0\\ \omega&\omega&\omega^2&1\\ 0&1&1&\omega\\ 0&\omega^2&\omega^2&\omega^2\end{pmatrix},\quad
\begin{pmatrix}\omega^2&1&0&\omega^2\\ \omega&1&1&\omega^2\\ 0&0&\omega&\omega\end{pmatrix},
\]
respectively. An exhaustive computation of the anticode profiles gives the following generalized weights and defects:
\[
\begin{array}{c|c|ll|ll}
 & k & d_r(\C) & \Delta_r(\C) & d_r(\C^{\perp_\sigma}) & \Delta_r(\C^{\perp_\sigma})\\ \hline
 \C_1 & 3 & (2,4,4) & (1,0,0) & (2,2,3,4,4) & (0,1,0,0,0)\\
 \C_2 & 5 & (1,2,2,4,4) & (1,1,1,0,0) & (2,2,4) & (1,2,0)\\
 \C_3 & 3 & (2,3,4) & (1,1,0) & (1,2,3,4,4) & (1,1,0,0,0)
\end{array}
\]
Thus $\C_1$ is NMDS with a QMDS dual, $\C_2$ is dually AMDS with $\Delta_{1+m}(\C_2)=\Delta_3(\C_2)=1$, and $\C_3$ is both NMDS and dually AMDS.
\end{example}

\section{Minimum-weight supports}
\label{sec:supports}

Throughout this section, $\C\leq \mathbb K^n$ denotes an $\mathbb F$-additive code, not necessarily $\mathbb K$-linear; all arguments use only its $\mathbb F$-linear structure. We first study the words of minimum weight with a prescribed support, then use duality to relate the minimum-weight supports of $\C$ and of $\C^{\perp_\sigma}$, first when $m\mid k$ and then when $m\nmid k$.

\begin{definition}
\label{def:min-weight-support}
Let $\C\leq \mathbb K^n$ be a nonzero $\mathbb F$-additive code with minimum distance $d$. For a $d$-subset $U\subseteq[n]$, put $\ell_U=\dim_{\mathbb F}\C(U)$. We call $U$ a \emph{minimum-weight support} of $\C$ if $\ell_U\geq1$, that is, if $U$ is the support of some codeword of weight $d$; in that case we say that $U$ has \emph{type} $\ell_U$. We denote by $\mathcal B(\C)$ the family of all minimum-weight supports of $\C$ and, for each $u\geq1$, by $\mathcal B_u(\C)=\{U\in\mathcal B(\C):\ \ell_U=u\}$ the subfamily of those of type $u$.
\end{definition}

\begin{lemma}
\label{lem:min-weight-support-subspace}
Let $\C\leq \mathbb K^n$ be a nonzero $\mathbb F$-additive code with minimum distance $d$, and let $U\subseteq[n]$ with $|U|=d$.
Then all nonzero words of $\C(U)$ have support exactly $U$, and
$\ell_U\leq m$.
In particular, the number of words of $\C$ with support exactly $U$ is $q^{\ell_U}-1$, and $\mathcal B(\C)=\bigcup_{u=1}^m\mathcal B_u(\C)$.
\end{lemma}

\begin{proof}
A nonzero word of $\C(U)$ has weight at least $d=|U|$, so its support is $U$. For $i\in U$, the map $\C(U)\to \mathbb K$, $c\mapsto c_i$, is therefore injective, and $\ell_U\leq m$.
\end{proof}

For $m=1$, every minimum-weight support has type $1$ and carries the $q-1$ nonzero multiples of one word, so types are a new feature of additive codes. For $q=m=2$, a support carries one or three codewords, which recovers the dichotomy for additive codes over $\mathrm{GF}(4)$ of \cite[Theorem~2.7(iii)]{KimPless}. The bound $\ell_U\le m$ is a local form of Theorem~\ref{thm:basic}\textup{(iii)}: when $k>m$, by Proposition~\ref{prop:support}, $\ell_U\leq m$ for every $d$-subset $U$ is equivalent to $d_{m+1}(\C)\geq d+1$.

We now relate the minimum-weight supports of $\C$ and of $\C^{\perp_\sigma}$, first when $m\mid k$. The basic tool is Proposition~\ref{prop:puncture}.

\begin{theorem}
\label{thm:complementary-minimum-supports}
Let $\C\leq \mathbb K^n$ be an $\mathbb F$-additive dually AMDS code with $k=\dim_{\mathbb F}\C=m\beta$, $\beta\ge1$. Put $d=d_1(\C)$ and $d'=d_1(\C^{\perp_\sigma})$.
Let $S\subseteq[n]$ with $|S|=d$ and $T=[n]\setminus S$. Then:
\begin{enumerate}[label=\textup{(\roman*)}]
\item $\dim_{\mathbb F}\C(S)=\dim_{\mathbb F}\C^{\perp_\sigma}(T)$;
\item $|\{c\in\C:\supp(c)=S\}|=|\{v\in\C^{\perp_\sigma}:\supp(v)=T\}|=q^{\ell_S}-1$,
where $\ell_S=\dim_{\mathbb F}\C(S)$;
\item complementation $S\mapsto[n]\setminus S$ is a bijection between $\mathcal B(\C)$ and
$\mathcal B(\C^{\perp_\sigma})$. Consequently $A_d(\C)=A_{d'}(\C^{\perp_\sigma})$.
\end{enumerate}
\end{theorem}

\begin{proof}
By Proposition~\ref{prop:dually-amds-additive-parameters}\textup{(i)}, $d=n-\beta$ and $d'=\beta$, so
$|T|=d'$. Part \textup{(i)} is Proposition~\ref{prop:puncture} applied to $T$, since $m|T|-k=0$, and \textup{(ii)} follows from \textup{(i)} and Lemma~\ref{lem:min-weight-support-subspace}, applied to $\C$ and to $\C^{\perp_\sigma}$. By \textup{(ii)}, $S\in\mathcal B(\C)$ if and only if $T\in\mathcal B(\C^{\perp_\sigma})$, which gives the bijection in \textup{(iii)}, and summing \textup{(ii)} over all $d$-subsets $S$ gives $A_d(\C)=A_{d'}(\C^{\perp_\sigma})$.
\end{proof}

For dually AMDS codes with $m\mid k$, every set of $d+1$ coordinates carries the same number of codewords.

\begin{proposition}
\label{prop:d-plus-1-positions}
Let $\C\leq \mathbb K^n$ be an $\mathbb F$-additive dually AMDS code with $k=\dim_{\mathbb F}\C=m\beta$ and $\beta\geq1$, and put $d=d_1(\C)=n-\beta$. Then for every
$S\subseteq[n]$ with $|S|=d+1$ one has $\dim_{\mathbb F}\C(S)=m$. Consequently:
\begin{enumerate}[label=\textup{(\roman*)}]
\item every nonzero word of $\C$ with support contained in $S$ has weight $d$ or $d+1$, and there are
exactly $q^m-1$ of them;
\item $\displaystyle\binom{n}{d+1}(q^m-1)=(n-d)A_d(\C)+A_{d+1}(\C)$;
\item if $A_{d+1}(\C)=0$, then $\displaystyle A_d(\C)=\frac{1}{n-d}\binom{n}{d+1}(q^m-1)$.
\end{enumerate}
\end{proposition}

\begin{proof}
The complement of $S$ has $\beta-1<d'$ elements, so \eqref{eq:small-T} gives $\dim_{\mathbb F}\C(S)=m\beta-m(\beta-1)=m$, and \textup{(i)} follows. For \textup{(ii)}, we count the pairs $(c,S)$ with $c\in\C\setminus\{0\}$, $|S|=d+1$ and $\supp(c)\subseteq S$: by \textup{(i)} there are $\binom{n}{d+1}(q^m-1)$ of them, and, on the other hand, a word of weight $d$ lies in $n-d$ such sets $S$ and a word of weight $d+1$ in exactly one.
\end{proof}

When $A_{d+1}=0$, this gives an arithmetic condition on the parameters.

\begin{corollary}
\label{cor:divisibility}
Let $\C\leq \mathbb K^n$ be an $\mathbb F$-additive dually AMDS code with $k=\dim_{\mathbb F}\C=m\beta$, $\beta\geq1$ and $d=n-\beta$. If $A_{d+1}(\C)=0$, then $\beta$ divides $\binom{n}{d+1}(q^m-1)$.
\end{corollary}

For instance, for $q=m=2$ this excludes $(n,\beta)=(5,2)$, since $3\binom{5}{4}=15$ is odd.

\begin{corollary}
\label{cor:formally-self-dual}
Let $\C\leq \mathbb K^n$ be an $\mathbb F$-additive dually AMDS code with $n=2d$ and $k=\dim_{\mathbb F}\C=md$. Then $A_i(\C)=A_i(\C^{\perp_\sigma})$ for
$0\leq i\leq n$, that is, $\C$ and $\C^{\perp_\sigma}$ have the same Hamming weight distribution, although in general $\C\neq\C^{\perp_\sigma}$.
\end{corollary}

\begin{proof}
Here $d'=\beta=d$, so $\C^{\perp_\sigma}$ is also dually AMDS with $\mathbb F$-dimension $md$ and minimum distance $d$, and $A_d(\C)=A_d(\C^{\perp_\sigma})$ by Theorem~\ref{thm:complementary-minimum-supports}\textup{(iii)}. By Theorem~\ref{thm:dually-amds-additive-distribution}\textup{(i)}, both weight distributions are determined by the same data.
\end{proof}

We now ask when the minimum-weight supports form a Steiner system. The answer depends on their types, and the first step is to look inside a set of $d+1$ coordinates.

\begin{proposition}
\label{prop:structure-inside-d-plus-1}
Let $\C\leq \mathbb K^n$ be an $\mathbb F$-additive dually AMDS code with $k=\dim_{\mathbb F}\C=m\beta$, $\beta\geq1$, $d=n-\beta$ and $A_{d+1}(\C)=0$.
Then, for every $S\subseteq[n]$ with $|S|=d+1$, we have $q^m-1=\sum_{i\in S}(q^{\ell_{S\setminus\{i\}}}-1)$. In particular, $S$ contains at least one minimum-weight support. Either $S$ contains exactly one, which then
carries $q^m-1$ codewords, so that $\ell_{S\setminus\{i\}}=m$, or $S$ contains at least two, and then every
minimum-weight support contained in $S$ has type $\ell_U<m$.
\end{proposition}

\begin{proof}
By Proposition~\ref{prop:d-plus-1-positions}, $\C(S)$ has $q^m-1$ nonzero words, and, since
$A_{d+1}=0$, each of them has support $S\setminus\{i\}$ for exactly one $i\in S$. Counting them with
Lemma~\ref{lem:min-weight-support-subspace} gives the identity, and the remaining statements follow from it.
\end{proof}

\begin{proposition}
\label{prop:support-types-steiner}
Let $\C\leq \mathbb K^n$ be an $\mathbb F$-additive dually AMDS code with $k=\dim_{\mathbb F}\C=m\beta$, $\beta\geq1$, $d=n-\beta$ and $d'=\beta$, and define $\mathcal B_u(\C^{\perp_\sigma})$ and $\mathcal B(\C^{\perp_\sigma})$ as in Definition~\ref{def:min-weight-support}, using $d'$-subsets. Then:
\begin{enumerate}[label=\textup{(\roman*)}]
\item For every $1\leq u\leq m$, complementation $U\mapsto[n]\setminus U$ is a bijection from $\mathcal B_u(\C)$
onto $\mathcal B_u(\C^{\perp_\sigma})$, and $A_d(\C)=\sum_{u=1}^m(q^u-1)\,|\mathcal B_u(\C)|$.
\item If $A_{d+1}(\C)=0$, then for every $(d+1)$-subset $S\subseteq[n]$, $\sum_{u=1}^m(q^u-1)\,|\{U\in\mathcal B_u(\C):U\subseteq S\}|=q^m-1$. Consequently, $\mathcal B(\C)$ forms an upper Steiner system $U(d+1,d,n)$ in the sense of \cite{FaldumWillems}, that is, every $(d+1)$-subset of $[n]$ contains a unique member of $\mathcal B(\C)$, if and only if
$\mathcal B_u(\C)=\emptyset$ for all $1\leq u<m$, i.e., $\dim_{\mathbb F}\C(U)\in\{0,m\}$ for every $d$-subset
$U\subseteq[n]$. In that case
\[
|\mathcal B(\C)|=|\mathcal B_m(\C)|=\frac{1}{n-d}\binom{n}{d+1}.
\]
\end{enumerate}
\end{proposition}

\begin{proof}
\textup{(i)} follows from Theorem~\ref{thm:complementary-minimum-supports}\textup{(i)} and Lemma~\ref{lem:min-weight-support-subspace}.

\textup{(ii)} The identity is Proposition~\ref{prop:structure-inside-d-plus-1} with the terms grouped by type. If $\mathcal B_u(\C)=\emptyset$ for all $u<m$, it reads
$(q^m-1)\,|\{U\in\mathcal B_m(\C):U\subseteq S\}|=q^m-1$, so every $S$ contains exactly one member of
$\mathcal B(\C)$. Conversely, suppose every $(d+1)$-subset contains exactly one member of $\mathcal B(\C)$, and let
$U\in\mathcal B_u(\C)$. Since $n-d=\beta\ge1$, there is a $(d+1)$-subset $S\supseteq U$, and the identity
for $S$ has the single term $q^u-1$, so $u=m$. In that case, each $U\in\mathcal B(\C)$ lies in $n-d$ sets $S$ and each $S$ contains exactly one $U$, which gives
$|\mathcal B(\C)|\,(n-d)=\binom{n}{d+1}$.
\end{proof}

In that case, the minimum-weight supports of the dual also form a Steiner system.

\begin{corollary}
\label{cor:ordinary-steiner}
Under the hypotheses of Proposition~\ref{prop:support-types-steiner}, suppose $A_{d+1}(\C)=0$ and $\dim_{\mathbb F}\C(U)\in\{0,m\}$ for every $d$-subset $U\subseteq[n]$. Then every $(\beta-1)$-subset of $[n]$ is contained in exactly one member of $\mathcal B(\C^{\perp_\sigma})$; that is, $\mathcal B(\C^{\perp_\sigma})$ is a Steiner system $S(\beta-1,\beta,n)$.
\end{corollary}

\begin{proof}
Let $T$ be a $(\beta-1)$-subset of $[n]$ and $S=[n]\setminus T$. By Proposition~\ref{prop:support-types-steiner}\textup{(ii)}, $S$ contains exactly one member $U$ of $\mathcal B(\C)$, and by Theorem~\ref{thm:complementary-minimum-supports}\textup{(iii)} the members of $\mathcal B(\C^{\perp_\sigma})$ containing $T$ are the complements of the members of $\mathcal B(\C)$ contained in $S$.
\end{proof}

When $n=2d$, Corollary~\ref{cor:formally-self-dual} shows that
$\C^{\perp_\sigma}$ has the same parameters and weight distribution as $\C$.
Assume further that $A_{d+1}(\C)=0$.
Then $A_{d+1}(\C^{\perp_\sigma})=0$ as well.
Suppose also that $\dim_{\mathbb F}\C(U)\in\{0,m\}$ for every $d$-subset $U$.
Since $|U^c|=d$,
Theorem~\ref{thm:complementary-minimum-supports}\textup{(i)} gives
$\dim_{\mathbb F}\C^{\perp_\sigma}(U)
=\dim_{\mathbb F}\C(U^c)\in\{0,m\}$.
Applying Proposition~\ref{prop:support-types-steiner}\textup{(ii)}
and Corollary~\ref{cor:ordinary-steiner} to both codes, we conclude that
$\mathcal B(\C)$ and $\mathcal B(\C^{\perp_\sigma})$ are both upper
Steiner systems $U(d+1,d,2d)$ and Steiner systems $S(d-1,d,2d)$,
each with $\frac{1}{d}\binom{2d}{d+1}$ blocks.

\begin{example}
\label{ex:no-steiner}
For $m=1$, Proposition~\ref{prop:support-types-steiner}\textup{(ii)} recovers the classical result of \cite{FaldumWillems}: the minimum-weight supports of a linear dually AMDS code with $A_{d+1}=0$ form an upper Steiner system $U(d+1,d,n)$, and by Corollary~\ref{cor:ordinary-steiner} those of its dual form an ordinary Steiner system $S(\beta-1,\beta,n)$. For $m>1$, the identity in Proposition~\ref{prop:support-types-steiner}\textup{(ii)} has other solutions. For $q=m=2$, it reads $3=\sum_{i\in S}(2^{\ell_{S\setminus\{i\}}}-1)$, so each $(d+1)$-subset contains either one support of type $2$ or three supports of type $1$. Both patterns occur among the $\mathbb F_2$-subspaces of $\mathbb F_4^4$ of $\mathbb F$-dimension $4$, the additive analogue of $[2d,d,d]$ codes with $d=2$. Of the $270$ such codes that are dually AMDS with $A_{d+1}=0$, $108$ have two minimum-weight supports, both of type $2$ and disjoint, so $\mathcal B(\C)$ is an upper Steiner system $U(3,2,4)$ and an ordinary Steiner system $S(1,2,4)$; the other $162$ have six minimum-weight supports, all of type $1$, so every pair of $[4]$ occurs and $\mathcal B(\C)$ is not an upper Steiner system. By Proposition~\ref{prop:d-plus-1-positions}\textup{(iii)}, $A_d=6$ in both families, and by Proposition~\ref{prop:support-types-steiner}\textup{(i)}, $\mathcal B(\C^{\perp_\sigma})$ consists of the complements of the members of $\mathcal B(\C)$, with the same types.

Hence, for $m>1$, the minimum-weight supports of a dually AMDS additive code with $A_{d+1}=0$ need not form an upper Steiner system. In the rank metric, by contrast, those of a $\mathbb K$-linear $[2d,d,d]$ dually AMRD code with $d\geq2$, $2d\leq m$ and no codewords of rank $d+1$ form a $q$-Steiner system $S_q(d-1,d,2d)$ \cite{ArRosWil}. We do not know whether an analogous statement holds for additive codes under additional hypotheses.

A single code can also mix supports of type $1$ and of type $2$, even with $n=2d$. The $\mathbb F_2$-span of the cyclic shifts of $(\omega,1,0,1,0,0,1,0,0,1,0,1)\in\mathbb F_4^{12}$ is the dodecacode, a trace-Hermitian self-dual $(12,2^{12},6)$ code, hence dually AMDS with $n=2d=12$, and $A_7=0$ because all its weights are even. As shown by Kim and Pless \cite{KimPless}, the supports
of the $396$ codewords of weight $6$, counted once per codeword, form
a $5$-$(12,6,3)$ design with $378$ blocks of multiplicity one and
$6$ blocks of multiplicity three. In our terminology, the $384$
distinct minimum-weight supports consist of $378$ supports of type
$1$ and $6$ supports of type $2$. Consequently, by
Proposition~\ref{prop:support-types-steiner}\textup{(ii)}, they do
not form an upper Steiner system.
\end{example}

When some minimum-weight support has type $m$, a residual argument bounds the length of every AMDS code of dimension $k>m$, whether or not $m$ divides $k$.

\begin{proposition}
\label{prop:full-support}
Let $\C\leq \mathbb K^n$ be an AMDS $\mathbb F$-additive code of dimension $k>m$, put $c=\lceil k/m\rceil$ and $d=d_1(\C)=n-c$, and assume $\mathcal B_m(\C)\neq\emptyset$. Then $d\leq2Q$, that is, $n\leq\lceil k/m\rceil+2Q$.
\end{proposition}

\begin{proof}
Let $S\in\mathcal B_m(\C)$ and $T=[n]\setminus S$, so $|T|=c$. By Lemma~\ref{lem:min-weight-support-subspace}, each coordinate map $\C(S)\to \mathbb K$, $i\in S$, is bijective, and the residual code $R=\pi_T(\C)$ has dimension $k-m>0$. Let $c'\in\C$ with $\pi_T(c')\neq0$. For each $i\in S$ there is exactly one $x\in\C(S)$ with $(c'+x)_i=0$, hence $\sum_{x\in\C(S)}\wt_S(c'+x)=d(Q-1)$, and some $x$ satisfies $\wt_S(c'+x)\leq d(Q-1)/Q$. Since $\wt(c'+x)\geq d$, we get $\wt_T(c')=\wt_T(c'+x)\geq d/Q$. Thus $d_1(R)\geq\lceil d/Q\rceil$, while the Singleton bound for $R$, of length $c$ and dimension $k-m$, gives $d_1(R)\leq c-\lceil(k-m)/m\rceil+1=2$.
\end{proof}

When $m\mid k$ and $k\geq2m$, the same bound holds for every AMDS code without the assumption $\mathcal B_m(\C)\neq\emptyset$ \cite[Theorem~1]{AldersonBall}. When $m\nmid k$, the assumption cannot be dropped, as Example~\ref{ex:fractional} shows.

We now turn to the case $m\nmid k$, where complementation shifts the size of the sets by one.

\begin{proposition}
\label{prop:complementary-supports-nondivisible}
Let $\C\leq \mathbb K^n$ be an $\mathbb F$-additive dually AMDS code with $k=\dim_{\mathbb F}\C=m\beta+b$, $0<b<m$ and $\beta\geq1$, so that
$d=d_1(\C)=n-\beta-1$ and $d'=d_1(\C^{\perp_\sigma})=\beta$. For $S\subseteq[n]$ and $T=[n]\setminus S$:
\begin{enumerate}[label=\textup{(\roman*)}]
\item if $|S|=d$, then $|T|=d'+1$ and $\dim_{\mathbb F}\C^{\perp_\sigma}(T)=m-b+\dim_{\mathbb F}\C(S)\geq m-b$;
\item if $|S|=d+1$, then $|T|=d'$ and $\dim_{\mathbb F}\C(S)=b+\dim_{\mathbb F}\C^{\perp_\sigma}(T)\geq b$; in particular, every
$(d+1)$-subset $S$ carries at least $q^b-1$ nonzero words of $\C$, of weight $d$ or $d+1$, and strictly more
if and only if $T\in\mathcal B(\C^{\perp_\sigma})$;
\item if $|S|=d+2\leq n$, then $\dim_{\mathbb F}\C(S)=m+b$.
\end{enumerate}
Moreover,
\[
(n-d)A_d(\C)+A_{d+1}(\C)=\binom{n}{d+1}(q^b-1)+q^b A_{d'}(\C^{\perp_\sigma}).
\]
\end{proposition}

\begin{proof}
Statements \textup{(i)} and \textup{(ii)} follow from Proposition~\ref{prop:puncture} applied to $T$, with $|T|=\beta+1$ and $|T|=\beta$, respectively, and the last assertion of \textup{(ii)} from Lemma~\ref{lem:min-weight-support-subspace} applied to $\C^{\perp_\sigma}$. For \textup{(iii)}, $|T|=\beta-1<d'$ and \eqref{eq:small-T} gives $\dim_{\mathbb F}\C(S)=k-m(\beta-1)=m+b$.

For the last identity, the left-hand side counts the pairs $(c,S)$ with $c\in\C\setminus\{0\}$, $|S|=d+1$ and $\supp(c)\subseteq S$, as in the proof of Proposition~\ref{prop:d-plus-1-positions}. By \textup{(ii)}, for a fixed $S$ we have
\[
|\C(S)\setminus\{0\}|=q^{b+\dim_{\mathbb F}\C^{\perp_\sigma}(T)}-1=(q^b-1)+q^b\bigl(q^{\dim_{\mathbb F}\C^{\perp_\sigma}(T)}-1\bigr),
\]
and summing over all $S$, whose complements $T$ run over all $d'$-subsets of $[n]$, gives the right-hand side by Lemma~\ref{lem:min-weight-support-subspace}.
\end{proof}

When $m\nmid k$, dually AMDS codes can be longer than $\lceil k/m\rceil+2Q$.

\begin{example}
\label{ex:fractional}
Let $q=3$, $m=2$ and $k=5$, so that $\mathbb K=\mathbb F_9$ and $Q=9$, and let $U_1,\ldots,U_{24}\leq\mathbb F_3^5$ be the $2$-dimensional subspaces spanned by the following pairs of vectors:
\begin{center}\footnotesize
\begin{tabular}{llll}
00001,00010 & 00001,00100 & 00110,10000 & 00112,11002\\
00121,12022 & 00122,01000 & 01001,10201 & 01002,10121\\
01010,10221 & 01012,10100 & 01020,10011 & 01021,10001\\
01100,10021 & 01101,10102 & 01102,10111 & 01110,10210\\
01111,10222 & 01120,10002 & 01201,10212 & 01210,10012\\
01212,10101 & 01220,10122 & 01221,10211 & 01222,10020
\end{tabular}
\end{center}
\medskip
\noindent\emph{The length-$24$ code.}
These blocks span $\mathbb F_3^5$, so by Proposition~\ref{prop:projective-support-equivalence} they define a code $\C$ of $\mathbb F_3$-dimension five, in which a nonzero message $v\in\mathbb F_3^5$ has a zero in position $i$ if and only if $U_i\subseteq v^\perp$. The numbers of hyperplanes of $\mathbb F_3^5$ containing $0,1,2,3$ of the blocks are $5,3,30,83$, respectively, and each hyperplane corresponds to two messages $\pm v$. Hence the weight enumerator is $W_{\C}(z)=1+166z^{21}+60z^{22}+6z^{23}+10z^{24}$, and $d_1(\C)=21=n-3$. Each block has rank two, while $U_1$ and $U_2$ meet in a line, so Proposition~\ref{prop:puncture} gives $d_1(\C^{\perp_\sigma})=2$, and both codes have defect one. Moreover, the $24$ blocks are distinct planes, so a subspace of codimension three in $\mathbb F_3^5$ contains at most one of them, with equality attained; hence $d_3(\C)=24-1=23$ and $\C$ is NMDS. Its length exceeds $\lceil k/m\rceil+2Q=21$.

\medskip
\noindent\emph{Maximum lengths.}
By \cite[Theorem~5]{KrotovKurzOvals}, the maximum length of an AMDS code with $q=3$, $m=2$ and $k=5$ is $27$. By \cite[Theorem~2(ii)]{KrotovKurzOvals}, in any such code of length at least $25$ the blocks are planes meeting pairwise trivially. Hence its dual has minimum distance at least three, so it is not dually AMDS, and, as for the code above, $d_3=n-1$, so it is NMDS. Thus the maximum length is $27$ for NMDS codes and $24$ for dually AMDS codes, the latter being attained by the code above.

\medskip
\noindent\emph{Minimum supports at the extremal quaternary lengths.}
For $q=m=2$ and $k\in\{5,7\}$, the maximum lengths of AMDS codes are $11$ and $12$, respectively \cite{BEFMP09,BMP21,Kurz35}, and both attain $\lceil k/m\rceil+2Q$. The following codes attain these lengths, are dually AMDS and NMDS, and have a minimum support of type two. Write $\mathbb F_4=\mathbb F_2(\omega)$, $\omega^2=\omega+1$, put $\eta=\omega^2$, and take the $\mathbb F_2$-span of the rows of each of the matrices
\begin{center}\footnotesize\setlength{\arraycolsep}{1.5pt}
$G_{11}=\left(\begin{array}{ccc|cccccccc}
  1&1&0&0&1&0&1&\omega&\eta&\omega&\eta\\
  \omega&0&1&0&\omega&1&\eta&\omega&0&\eta&1\\
  0&\omega&\omega&0&0&\omega&\omega&1&1&\eta&\eta\\
  0&0&0&1&1&1&1&1&1&1&1\\
  0&0&0&\omega&\omega&\omega&\omega&\omega&\omega&\omega&\omega
 \end{array}\right)$,\quad
$G_{12}=\left(\begin{array}{cccc|cccccccc}
  \omega&\eta&\omega&\eta&0&1&0&1&0&1&0&1\\
  \omega&0&\eta&1&0&\omega&1&\eta&0&\omega&1&\eta\\
  1&1&\eta&\eta&0&0&\omega&\omega&0&0&\omega&\omega\\
  1&1&1&1&0&0&0&0&1&1&1&1\\
  \omega&\omega&\omega&\omega&0&0&0&0&\omega&\omega&\omega&\omega\\
  0&0&0&0&1&1&1&1&1&1&1&1\\
  0&0&0&0&\omega&\omega&\omega&\omega&\omega&\omega&\omega&\omega
 \end{array}\right)$.
\end{center}
In either matrix, the last two rows and their sum vanish to the left of the vertical line and are the constant words with entries $1$, $\omega$ and $\eta$ on the last eight positions. Since the other rows, restricted to the left part, are independent over $\mathbb F_2$, the shortening on the last eight positions has dimension two. Enumerating the $2^k$ messages gives the weight enumerators and the numbers of distinct minimum supports of each type:
\[
\begin{array}{c|c|l|cc}
 n & k & W_{\C}(z) & \#\text{ type one} & \#\text{ type two}\\ \hline
 11 &5 &1+15z^8+16z^9             &12&1\\
 12 &7 &1+45z^8+64z^9+18z^{12}    &36&3
\end{array}
\]
In particular, $d_1=8$ in both cases, so the last eight positions form a minimum support of type two. Expanding each coordinate into two binary columns, at length $11$ each block has rank two and the first two blocks together have rank three, so $d_1(\C^{\perp_\sigma})=2$; at length $12$ all $66$ pairs of blocks have rank four and the first three blocks have rank five, so $d_1(\C^{\perp_\sigma})=3$. By Proposition~\ref{prop:dually-amds-additive-parameters}\textup{(ii)}, both codes are dually AMDS.

The $11$ coordinate planes of $G_{11}$ are distinct, so, as above, $d_3=10$ and the length-$11$ code is also NMDS. For the code $\C$ generated by $G_{12}$, let $\D\leq_{\mathbb F_2}\C$ have binary dimension three. Each of its seven nonzero words has weight at least eight, and at each coordinate the projection $\D\to\mathbb F_4$ has binary rank at most two, so at most six words of $\D$ are nonzero there. Counting the total weight of $\D$ by words and by coordinates gives $7\cdot8\leq6\,|\supp(\D)|$, so $d_3(\C)\geq\lceil 56/6\rceil=10$, while the generalized Singleton bound gives $d_3(\C)\leq12-\lfloor(7-3)/2\rfloor=10$. Since $d_1(\C)=8$, the code is NMDS.

\end{example}

\section{Stabilizer codes and open problems}
\label{sec:quantum}

By Proposition~\ref{prop:defect}, the set of $i\in\{1,\ldots,c\}$, with $c=\lceil k/m\rceil$, for which $\C$ is $(1+(i-1)m)$-MDS is either empty or of the form $\{i_0,\ldots,c\}$; in the latter case we say that $\C$ has \emph{degree} $\deg(\C)=i_0-1$, so that $\deg(\C)=0$ exactly for MDS and QMDS codes. When $m\mid k$, Theorem~\ref{thm:r-mds-dual} shows that $\C$ has a degree if and only if $d_1(\C^{\perp_\sigma})\geq2$, and then $\deg(\C)=\max\{0,\beta+1-d_1(\C^{\perp_\sigma})\}$. We record the consequences for trace-Hermitian self-orthogonal codes, first in algebraic form and then for quantum stabilizer codes \cite{Calderbank}.

\begin{corollary}
\label{cor:hermitian-degree}
Let $m$ be even, let $\sigma(a)=a^{q^{m/2}}$, and let $\C\leq\C^{\perp_\sigma}\leq \mathbb K^n$ be a trace-Hermitian self-orthogonal $\mathbb F$-additive code of dimension $k=m\beta$ with $2\leq\beta\leq n/2$.
\begin{enumerate}[label=\textup{(\roman*)}]
\item If $\C$ has a degree, then $\deg(\C)=\beta+1-d_1(\C^{\perp_\sigma})$.
\item $d_1(\C^{\perp_\sigma})\geq\beta$ if and only if $\C$ is $(m{+}1)$-MDS. In that case, $d_1(\C^{\perp_\sigma})=\beta+1$ if and only if $\C$ is MDS, that is, $\deg(\C)=0$, and $d_1(\C^{\perp_\sigma})=\beta$ if and only if $\C$ is $(m{+}1)$-MDS but not MDS, that is, $\deg(\C)=1$. In the latter case, $\C^{\perp_\sigma}$ is AMDS, and this occurs in particular if $\C$ is NMDS.
\item If $n=2\beta$ and $\C$ is NMDS, then $d_1(\C)=d_1(\C^{\perp_\sigma})=\beta$.
\end{enumerate}
\end{corollary}

\begin{proof}
Part \textup{(i)} follows from the formula for $\deg(\C)$ above, since $d_1(\C^{\perp_\sigma})\leq\beta+1$ by the Singleton bound, \textup{(ii)} from Corollary~\ref{thm:mplus1-dual}, and \textup{(iii)} from Theorem~\ref{thm:nmds-dually-amds}.
\end{proof}

We use the finite-field stabilizer construction of \cite{Calderbank,KKKS06}. Write $q=p^s$ with $p$ prime. On a system of $n$ qudits of dimension $q$, a Pauli label has the form $(a\mid b)\in\mathbb F_q^{2n}$, and the commutation pairing is the prime-field trace of the symplectic form $B((a\mid b),(c\mid d))=a\cdot d-b\cdot c$. The labels of a stabilizer form an additive subgroup $\C$ that is self-orthogonal for $\Tr_{\mathbb F_q/\mathbb F_p} B$, and we write $\C^{\perp_s}$ for its dual with respect to this trace pairing. The weight of a label is the number of coordinates $i$ with $(a_i,b_i)\ne(0,0)$. If $\C$ is $\mathbb F_q$-linear, $\C^{\perp_s}$ is also its dual for $B$, so Remark~\ref{rem:general-forms} applies with $m=2$ over $\mathbb F_q$. When $q$ is even, the form $\Tr_{\mathbb F_{q^2}/\mathbb F_q}(xy^q)$ on one coordinate is alternating and nondegenerate, and a symplectic basis of $\mathbb F_{q^2}$ over $\mathbb F_q$ identifies it with $B$ on that coordinate; in this case, Corollary~\ref{cor:hermitian-degree} applies directly to trace-Hermitian self-orthogonal codes.

Suppose that $\C$ is $\mathbb F_q$-linear of dimension $n-k'$ with $k'>0$. The corresponding code has parameters $[[n,k',d_Q]]_q$, where $d_Q$ is the least weight of a label in $\C^{\perp_s}\setminus\C$, and it is pure when $d_Q=d_1(\C^{\perp_s})$. Write $\delta_Q=n-k'-2d_Q+2$ for its quantum Singleton defect. For a pure code, since $\dim_{\mathbb F_q}\C^{\perp_s}=n+k'$,
\[
 \Delta_1(\C^{\perp_s})
 =n-\left\lceil\frac{n+k'}{2}\right\rceil+1-d_Q
 =\left\lfloor\frac{\delta_Q}{2}\right\rfloor .
\]
Hence $\delta_Q=0$ gives an MDS dual label space, $\delta_Q=1$ a QMDS dual label space of fractional alphabet dimension, and a pure code has $\Delta_1(\C^{\perp_s})=1$ if and only if $\delta_Q\in\{2,3\}$. When $\delta_Q=2$ and the code comes from the Hermitian construction of \cite[Theorem~2.1]{BHMM24}, it is quantum Hermitian almost MDS in the sense of \cite[Definition~4.3]{BHMM24}.

Now let $n-k'=2\beta$ with $\beta\geq2$. When the classical degree exists, it is $\deg(\C)=\beta+1-d_1(\C^{\perp_s})$, which equals $\delta_Q/2$ for a pure code; in general, $\delta_Q/2\leq\deg(\C)$. If $\C$ is $3$-MDS, Corollary~\ref{thm:mplus1-dual} gives $d_1(\C^{\perp_s})\geq\beta$, and since $d_1(\C^{\perp_s})\leq d_Q\leq\beta+1$ by the quantum Singleton bound, $d_Q\in\{\beta,\beta+1\}$ whether or not the code is pure. If $\C$ is MDS, then $d_1(\C^{\perp_s})=\beta+1$ and the quantum code is MDS.

For a stabilizer state, $|\C|=q^n$ and $\C=\C^{\perp_s}$. Since, under partial trace, only the stabilizers supported on $A\subseteq[n]$ survive, the reduced state on $A$ is proportional to a projection of rank $q^{|A|}/|\C(A)|$, and its entropy, in units of $\log q$, is $|A|-\log_q |\C(A)|$; for an $\mathbb F_q$-linear label space this is $|A|-\dim_{\mathbb F_q}\C(A)$. In particular, the state is $t$-uniform if and only if $d_1(\C)\geq t+1$ \cite{Scott04}, and the anticode profile gives the minimum entropy among all subsystems of each size.

\begin{corollary}
\label{cor:quantum-length}
Let $\C$ be the additive label group of an $[[n,k',d_Q]]_q$ stabilizer code, with $n-k'$ even and $n-k'\geq4$, and suppose that $\C$ and $\C^{\perp_s}$ are both AMDS, using the prime field as base field and the $q^2$ Pauli labels per coordinate as alphabet. Then $d_1(\C)=(n+k')/2$ and $d_1(\C^{\perp_s})=(n-k')/2$. If $k'>0$, the quantum code is pure with $d_Q=(n-k')/2$ and $\delta_Q=2$.
\end{corollary}

\begin{proof}
In alphabet units, $\C$ and $\C^{\perp_s}$ have dimensions $(n-k')/2$ and $(n+k')/2$, which gives the two distances. If $k'>0$, then $d_1(\C)>d_1(\C^{\perp_s})$, so every minimum word of $\C^{\perp_s}$ lies outside $\C$, and the code is pure with $d_Q=(n-k')/2$.
\end{proof}

For example, the normalizer label space of the Steane code $[[7,1,3]]_2$ is $H\otimes_{\mathbb F_2}\mathbb F_4$, with $H$ the binary Hamming code; its minimum distance is three and the stabilizer has minimum distance four, as in Corollary~\ref{cor:quantum-length}.

Theorem~\ref{thm:complementary-minimum-supports} and Propositions~\ref{prop:d-plus-1-positions} and~\ref{prop:structure-inside-d-plus-1} also describe the individual minimum supports of a stabilizer state and their local counts, under the respective hypotheses. For odd $n\geq3$, consider a stabilizer state whose label space $\C$ is $\mathbb F_q$-linear and AMDS. Then $d_1(\C)=(n-1)/2$, so the state is $(n-3)/2$-uniform, and by Theorem~\ref{thm:r-mds-dual} with $m=2$, $i=2$ and $j_0=2$, the self-dual code is NMDS if and only if $d_2(\C)>(n-1)/2$, that is, if and only if $\dim_{\mathbb F_q}\C(A)\leq1$ for every set $A$ of $(n-1)/2$ qudits, or equivalently each such set has entropy at least $(n-3)/2$ in units of $\log q$.

For a seven-qutrit example, let $\Gamma$ be the symmetric zero-diagonal $7\times7$ matrix over $\mathbb F_3$ with entries $1$ on the edges $13,14,24,34,45,56,67$, entries $2$ on the edges $23,47$, and zeros elsewhere. The graph label space $\C=\{(x\mid x\Gamma):x\in\mathbb F_3^7\}$ is symplectically self-dual, and for each $A\subseteq[7]$ its shortening has dimension $|A|-\operatorname{rank}\Gamma_{A,A^c}$. All $21$ pairs have cut rank two, every triple has positive cut rank because the graph is connected, and $A=\{1,2,3\}$ has cut rank one, so $\dim\C(A)=2$ and $\dim\C(A^c)=3$. Hence $d_1=d_2=3$ and $d_3=4$. The code and its dual are AMDS, but the Singleton bound for $d_3$ is five, so the code is not NMDS.

In the $\mathbb F_q$-linear setting with $k'>0$,
let $\C_{\max}$ be a symplectically self-dual subspace satisfying
$\C\leq\C_{\max}=\C_{\max}^{\perp_s}\leq\C^{\perp_s}$.
In the stabilizer-based ramp secret sharing scheme of Matsumoto
\cite[Definition~15 and Theorem~16]{Mat20}, the relative generalized
symplectic weights of the pairs $(\C_{\max},\C)$ and
$(\C^{\perp_s},\C_{\max})$ provide lower bounds on the privacy
thresholds and upper bounds on the reconstruction thresholds,
respectively. It would be of interest to develop a theory of relative
generalized Singleton defects for such nested pairs of codes.

We end with some open questions. Which $\mathbb K$-linear MDS codes admit a transversal subcode of $\mathbb F$-dimension $m\beta$ that is not $\mathbb K$-linear? Generalized Reed--Solomon codes do, and the single-parity-check code of length $2Q+3$ has no transversal subcode at all. For $m>1$, which configurations of the support types in Proposition~\ref{prop:support-types-steiner} occur, and for which parameters do the minimum supports of a code and its dual give the Steiner systems of Corollary~\ref{cor:ordinary-steiner}?

For integral dimension $\beta=k/m\geq2$, every AMDS
additive code satisfies $n\leq\beta+2q^m$. Necessary conditions for
equality and constructions attaining this bound for certain parameters
are given in \cite{AldersonBall,AldersonLength}. When equality cannot
be attained, determining the maximum length remains an open problem
in general. For $q=m=2$ and $\beta=3$, the maximum length is $9$: puncturing a longer code to length ten would leave minimum distance at least seven, contrary to \cite[Table~I]{BEFMP09}, and the $[9,3,6]_4$ code of a plane $3$-arc in \cite[Corollary~3.6.5]{deBoer97} has dual distance three, because its columns are projectively distinct and three of them are collinear. In fractional dimension, for which parameters is the bound \eqref{eq:amds-fractional-length} sharp, and when is the maximum length of dually AMDS codes smaller than that of NMDS codes, as in Example~\ref{ex:fractional}?

Finally, which additive NMDS codes, for instance those of Example~\ref{ex:fractional}, can be realized by labels that are self-orthogonal for the Pauli commutation pairing \cite{KKKS06,BHMM24}? Such realizations would allow the generalized weights to be studied together with the quantum distance and the subsystem entropies.

\backmatter

\bmhead{Acknowledgements}
Part of this work was carried out during Javier de la Cruz's
research stay at the Mathematisches Institut, University of Bayreuth,
Germany, from June 9 to July 8, 2025. He gratefully acknowledges the
German Academic Exchange Service (DAAD) for supporting this visit.
E.~Mart\'inez-Moro is partially supported by Grant SAGACT-1 PID2022-138906NB-C21 (2023/2027), funded by MCIN/AEI/10.13039/501100011033 (Ministerio de Ciencia e Innovaci\'on, Agencia Estatal de Investigaci\'on) and by FEDER ``Una manera de hacer Europa'', and by the Department of Education of the Junta de Castilla y Le\'on and FEDER Funds (Reference: CLU-2025-1-02-IMUVA).

\section*{Declarations}

\begin{itemize}
\item \textbf{Competing interests.} The authors declare that they have no known competing financial interests or personal relationships that could have appeared to influence the work reported in this paper.
\item \textbf{Data availability.} All data generated or analysed during this study are included in this article.
\end{itemize}

\end{document}